\pdfoutput=1
\ifdefined\pdfsuppresswarningpagegroup\pdfsuppresswarningpagegroup=1\fi
\documentclass[11pt,a4paper]{article}
\usepackage{jheppub}
\usepackage[T1]{fontenc}
\usepackage{lmodern,booktabs}
\usepackage[protrusion=false]{microtype}
\usepackage{placeins}
\hypersetup{pdfauthor={Ubaid Tantary and Qianqian Du},pdftitle={Three-loop sum-integrals and the free energy of hot N=1 and N=2 supersymmetric Yang-Mills theories},bookmarksdepth=2}
\newcommand{\dd}{\mathrm d}

\newcommand{\sumintsign}[1]{%
  \ooalign{$#1\sum$\cr\hidewidth$#1\int$\hidewidth\cr}}
\newcommand{\sumintline}{%
  \hbox{\vphantom{$\textstyle\sum$}%
    \smash{\raise0.4\fontdimen22\textfont2\hbox{\scalebox{0.6}{\sumintsign\displaystyle}}}}}

\let\si\sumint
\newcommand{\e}{\epsilon}
\newcommand{\ii}{\int_0^\infty}
\newcommand{\cM}{\mathcal M}
\newcommand{\cF}{\mathcal F}
\newcommand{\cN}{\mathcal N}

\newcommand{\gE}{\gamma_{\rm E}}
\newcommand{\half}{\tfrac12}
\newcommand{\zone}{\frac{\zeta'(-1)}{\zeta(-1)}}
\newcommand{\zthree}{\frac{\zeta'(-3)}{\zeta(-3)}}
\newcommand{\pref}{\frac{1}{(4\pi)^2}\left(\frac{T^2}{12}\right)^2}
\newcommand{\lfac}{\left(\frac{\Lambda}{4\pi T}\right)^{6\e}}
\newcommand{\msf}{\left(\frac{e^{\gE}\Lambda^2}{4\pi}\right)}
\newcommand{\dw}{\delta_{\omega,0}}
\newcommand{\rb}{\bar r}

\newcommand{\Iball}[1]{I_{\rm ball}^{#1}}
\newcommand{\Ibsum}{\Iball{bb}+\Iball{ff}-2\Iball{bf}}
\newcommand{\bmf}{(b_1-f_1)}

\newcommand{\mub}{\Lambda}
\newcommand{\cD}{\mathcal D}
\newcommand{\DRb}{\overline{\rm DR}}
\newcommand{\MSb}{\overline{\rm MS}}
\newcommand{\lp}[1]{\left(\frac{\lambda}{\pi^2}\right)^{#1}}
\newcommand{\arx}[1]{\href{https://arxiv.org/abs/#1}{\texttt{#1}}}
\newcommand{\csec}[1]{section~\ref{#1}}
\newcommand{\app}[1]{appendix~\ref{#1}}
\makeatletter
\renewcommand{\@fpheader}{\mbox{}}
\makeatother
\usepackage{amssymb}
\graphicspath{{figures/}}
\allowdisplaybreaks[2]
\newcommand{\beq}{\begin{equation}}
\newcommand{\eeq}{\end{equation}}
\newcommand{\bqa}{\begin{eqnarray}}
\newcommand{\eqa}{\end{eqnarray}}

\title{Three-loop sum-integrals and the free energy of hot
{\boldmath$\cN=1$} and {\boldmath$\cN=2$} supersymmetric Yang--Mills theories}
\author[a]{Ubaid Tantary}
\author[b,c]{and Qianqian Du}
\affiliation[a]{Department of Mathematics and Natural Sciences,
Prince Mohammad Bin Fahd University, Al Khobar 31952, Saudi Arabia}
\affiliation[b]{Department of Physics, Guangxi Normal University,
Guilin 541004, China}
\affiliation[c]{Guangxi Key Laboratory of Nuclear Physics and Technology,
Guilin 541004, China}
\emailAdd{utantary@pmu.edu.sa}
\emailAdd{dqianqian@mailbox.gxnu.edu.cn}
\abstract{We show that the cancellation found by Arnold and Zhai
in the three-loop free energy of hot gauge theories follows from a
single integration by parts at fixed Matsubara frequency. For massless
boson and fermion loops, we derive a first-order differential equation
relating the $00$ component of the one-loop self-energy to its trace
in $d$ spatial dimensions. At $d=3$, the terms that cancel form a total
derivative in the radial momentum. We use the $d$-dimensional equation
to reduce the hard three-loop sum-integrals in pure $\cN=1$ and $\cN=2$ supersymmetric Yang--Mills theories
with gauge group $SU(N_c)$. We calculate the soft contribution in a
three-dimensional effective theory and obtain the free energy through
order $\lambda^{5/2}$ in the 't~Hooft coupling $\lambda=g^2N_c$.
For $\cN=1$, we recover the QCD result for one adjoint Majorana
fermion after conversion of the coupling. For $\cN=2$, we determine
the electric and scalar mass parameters at two loops and evaluate the
three-loop vacuum diagrams with two different masses. Neither theory
has a term of order $\lambda^{5/2}\ln\lambda$.}
\begin{document}
\maketitle
\section{Introduction}
The free energy density $\cF$ of a nonabelian gauge theory at high
temperature $T$ involves the momentum scales $T$, $gT$ and $g^2T$,
where $g$ is the gauge coupling~\cite{Kapusta,GPY,Linde}. In quantum
chromodynamics (QCD) it has been calculated through order
$g^5$~\cite{AZ1,AZ2,ZK,BN}. The scale $g^2T$ first contributes at
order $g^6$. Since static magnetic fields are unscreened in
perturbation theory~\cite{GPY,Linde}, the constant at this order
contains a nonperturbative contribution. The coefficient of
$g^6\ln g$ can be calculated perturbatively~\cite{KLRS}. Through
order $g^5$ the contribution from the hard scale $T$ can be
calculated in strict perturbation theory and that from the soft
scale $gT$ in a three-dimensional effective theory~\cite{BN0,BN}.

At order $g^4$ the hard contribution contains three-loop sum-integrals
with two one-loop self-energy insertions on a gluon line. In three
spatial dimensions the contraction gives $\Pi_L^2+2\Pi_T^2$, where
the longitudinal and transverse parts $\Pi_L$ and $\Pi_T$ are in
general independent functions. For massless one-loop insertions,
Arnold and Zhai~\cite{AZ1} found a cancellation. In $d=3-2\e$ spatial
dimensions, after the static subtraction, the term quadratic in the
thermal self-energy reduces through order $\e^0$ to the sum of the
squared thermal scalar bubble over the external momentum plus a
product of three one-loop sum-integrals. After eq.~(H27) they remarked,
``One wonders if there's an easier way to get (H27).''

In this paper, we show that the cancellation follows from eq.~(H18)
of ref.~\cite{AZ1}.
At each Matsubara frequency, the terms that cancel form a total
derivative with respect to the magnitude of the spatial momentum.
For the static mode, the surface term at zero momentum vanishes only
after subtraction of the zero-momentum self-energy. Schr\"oder
showed in appendix~D of ref.~\cite{Schroder} that the nonlocal part
of the symmetrized coordinate-space kernel is proportional to $3-d$.
We derive a radial equation
for the massless one-loop self-energy in $d$ dimensions, which holds
for both bosonic and fermionic loops. The coefficient of the
longitudinal integral that remains after integration by parts is
proportional to $d-1-\alpha$, where $\alpha$ is the power of the common
propagator. For the free energy, $\alpha=2$ and the coefficient is of order
$\e$. In the combination of bosonic and fermionic bubbles that occurs
below, the integral is finite and drops out as $\e\to0$.

We apply the reduction to pure $\cN=1$ and $\cN=2$ supersymmetric
Yang--Mills (SYM) theories at zero chemical potential. The gauge
group is $SU(N_c)$, where $N_c$ is the number of colors. We expand
in the 't~Hooft coupling $\lambda=g^2N_c$. In both theories the
numbers of bosonic and fermionic degrees of freedom are equal.
The three-loop diagrams therefore
contain the square of the difference of a bosonic and a fermionic
bubble, and the vacuum parts cancel in this difference before the last
momentum integration.
The same combination appears in earlier calculations of the free
energy of supersymmetric gauge theories~\cite{DST,ADST,TD}.

The term of order $\lambda^{5/2}$ comes entirely from the soft
scale $\sqrt{\lambda}T$. As in QCD~\cite{BN}, we need the three-loop
vacuum diagrams of the effective theory and the two-loop mass
corrections in the one-loop diagrams. For $\cN=1$, the only massive
field at $\e=0$ is the timelike component $A_0$ of the gauge field.
For $\cN=2$, there are also two real adjoint scalars. Their mass
differs from the electric mass already at leading order, so that the
three-loop integrals involve two different masses. We calculate the
vacuum diagrams for an arbitrary number of adjoint scalars. Without
these scalars we recover the result of Braaten and Nieto~\cite{BN}.

We use regularization by dimensional reduction (RDR)~\cite{Siegel79,CJvN},
where the gauge field has $2\e$ extra components. In the effective
theory, these components are scalars. Their contribution to the trace of the static
self-energy is of order $\e$. Since this trace multiplies a pole in
the counterterm of the unit operator, the extra components give a
finite contribution to the free energy.

The terms through order $\lambda^{3/2}$ were calculated in
refs.~\cite{VM,Paik:2009iz}. For $\cN=1$, we can also obtain the
free energy through order $\lambda^{5/2}$ from the QCD results of
refs.~\cite{ZK,BN} for one adjoint Majorana fermion. This checks both
the reduction and the contribution of the extra components. For
$\cN=2$, we extend the calculation of ref.~\cite{TD} from order
$\lambda^2$ to order $\lambda^{5/2}$.

The paper is organized as follows. In \csec{sec:az} we derive the cancellation of Arnold and Zhai.
In sections~\ref{sec:radial} and~\ref{sec:weighted} we extend it to
$d$ spatial dimensions and to fermion loops. We calculate the hard
contribution in \csec{sec:individual}, determine the parameters of the
effective theory in \csec{sec:matching} and calculate the soft contribution
in \csec{sec:soft}. We present our results in \csec{sec:results}
and conclude in \csec{sec:conclusions}. The integrals and the
contributions of the individual diagrams are given in the appendices.

\section{The cancellation of Arnold and Zhai}\label{sec:az}
We first derive eq.~(H27) of ref.~\cite{AZ1} and use their notation
for the scalar bubble $\Pi$ and for $\bar\Pi_{\mu\nu}$, which has the
form of the one-loop self-energy in scalar electrodynamics.
All frequencies in this section are bosonic. We write
$P=(\omega,\mathbf p)$, $p=|\mathbf p|$ and $P^2=\omega^2+p^2$,
and similarly for other momenta. Our integration measure is
\begin{equation}
 \si_P=T\sum_{\omega=2\pi nT}\int_p,\qquad
 \int_p=\left(\frac{e^{\gE}\Lambda^2}{4\pi}\right)^\e
 \int\frac{\dd^d p}{(2\pi)^d},\qquad d=3-2\e .
\end{equation}
Here $n$ is an integer, $\gE$ is Euler's constant and $\Lambda$ is the
renormalization scale. For the loop momentum we write
$Q=(Q_0,\mathbf q)$, and $b_1=\si_Q 1/Q^2$ is the tadpole.
In sections~\ref{sec:az}--\ref{sec:weighted}, $\mu,\nu$ run over
$d+1$ Euclidean components and $i,j$ over $d$ spatial components.
The two one-loop functions are
\begin{align}
 \Pi(P)&=\si_Q\frac{1}{Q^2(Q+P)^2},\\
 \bar\Pi_{\mu\nu}(P)&=2b_1\delta_{\mu\nu}
 -\si_Q\frac{(2Q+P)_\mu(2Q+P)_\nu}{Q^2(Q+P)^2}.
 \label{eq:azbar}
\end{align}
The superscript $(T)$ denotes the difference between the sum-integral
and its zero-temperature limit. With $\dw$ the Kronecker delta,
the static subtraction is
$\Delta\bar\Pi^{(T)}_{\mu\nu}(P)=
\bar\Pi^{(T)}_{\mu\nu}(P)-\dw\bar\Pi^{(T)}_{\mu\nu}(0)$.
At zero momentum a spatial integration by parts gives
$\si_Q q_i q_j/(Q^2)^2=\delta_{ij}b_1/2$, and therefore
$\bar\Pi^{(T)}_{ij}(0)=0$ and $\bar\Pi^{(T)}_{00}(0)=2(d-1)b_1$.

\subsection{Separating the tadpole}
We introduce two functions of $p$ at fixed $\omega$,
\begin{equation}
 \rho=\Pi^{(T)}(P)-\frac{2(1-\dw)b_1}{P^2},\qquad
 f=\frac12\left(\Pi^{(T)}(P)-\frac{\Delta\bar\Pi^{(T)}_{00}(P)}{p^2}\right).
 \label{eq:azrf}
\end{equation}
For $\omega\ne0$, these definitions give $\widehat\Pi^{(T)}=\rho$
and $\widehat\Pi^{(T)}_{00}/p^2=\rho-2f$ in
eqs.~(H12) and (H13) of ref.~\cite{AZ1}. At $\omega=0$ the subtraction
is already included in $f$ and $\rho=\Pi^{(T)}$.

By spatial rotational invariance and $P_\mu\Delta\bar\Pi^{(T)}_{\mu\nu}=0$,
the square of $\Delta\bar\Pi^{(T)}_{\mu\nu}$ is fixed by its $00$
component and its trace, as in eq.~(H6) of ref.~\cite{AZ1}. In our
notation the space-time dimension is $d+1$. By eq.~\eqref{eq:azrf},
$\Delta\bar\Pi^{(T)}_{00}/p^2=\Pi^{(T)}-2f$, and the trace of
eq.~\eqref{eq:azbar} is
$\Delta\bar\Pi^{(T)}_{\mu\mu}/P^2
=\Pi^{(T)}+2{(d-1)}{(1-\dw)}b_1/P^2=d\,\Pi^{(T)}-(d-1)\rho$, so that
\begin{align}
 \frac{[\Delta\bar\Pi^{(T)}_{\mu\nu}(P)]^2}{(P^2)^2}
 &=\left(\frac{\Delta\bar\Pi^{(T)}_{00}}{p^2}\right)^2
 +\frac1{d-1}\left(\frac{\Delta\bar\Pi^{(T)}_{\mu\mu}}{P^2}
 -\frac{\Delta\bar\Pi^{(T)}_{00}}{p^2}\right)^2\nonumber\\
 &=\left[\Pi^{(T)}\right]^2+\frac{4(d-1)(1-\dw)b_1^2}{(P^2)^2}
     +\frac{4d}{d-1}f^2-4 f\rho .
 \label{eq:azsquare}
\end{align}
Only the last two terms need to be combined. Their integrals are
finite, so we can set $d=3$ in these terms, and we keep $d$ in the first
two terms, which contain ultraviolet poles.

\subsection{The radial derivative}
For fixed $\omega$ we will show that
\begin{equation}
 3 f+p\,\partial_p f=\rho .\label{eq:azderiv}
\end{equation}
This follows directly from the coordinate-space expressions of
Arnold and Zhai. As in ref.~\cite{AZ1} we use $\rb=2\pi T r$, where
$r$ is the distance in coordinate space, and we write
\begin{equation}
 g_\omega(r)=e^{-|\omega|r}
 \left(\coth\rb-\frac1{\rb}-(1-\dw)\frac{\rb}{3}\right).
 \label{eq:gomega}
\end{equation}
For $\omega\ne0$, eqs.~(2.20) and (H15)--(H18) of ref.~\cite{AZ1}
give, with $j_0(z)=\sin z/z$,
\begin{align}
 \rho&=\frac{T}{4\pi}\ii\dd r\,g_\omega(r)j_0(pr),&
 \rho-2f&=-\frac{T}{4\pi}\ii\dd r\,g_\omega(r)j_0''(pr).
 \label{eq:h18}
\end{align}
Primes on $j_0$ denote derivatives with respect to its argument.
For $\omega=0$ the subtraction at $p=0$ replaces $j_0(pr)$ by
$j_0(pr)-1$ in the transform of $g_0''(r)$, as in eq.~(H24),
and integrating twice by parts gives eq.~\eqref{eq:h18} also in this
case. At the origin $j_0(pr)-1=O(r^2)$, and at infinity $g_0$
is bounded and $g_0'$ tends to zero. The oscillatory integrals
can be defined with a factor $e^{-\eta r}$ followed by $\eta\to0^+$.

Since $j_0+j_0''=2j_1(z)/z$, where $j_1=-j_0'$, we have
\begin{equation}
 f=\frac{T}{4\pi}\ii\dd r\,g_\omega(r)\frac{j_1(pr)}{pr}.
\end{equation}
The identity $(z^2j_1)'=z^2j_0$ gives
$\partial_p(p^3 f)=p^2\rho$, which proves eq.~\eqref{eq:azderiv}.
The result is particularly simple in three dimensions in terms of
the transverse and longitudinal pieces of eq.~(H3) of
ref.~\cite{AZ1}. After the tadpole term $\Pi^{(T)}-\rho$ has been
subtracted, the transverse piece of
$\Delta\bar\Pi^{(T)}_{\mu\nu}/P^2$ is $f$ and the longitudinal piece
is $\rho-2f=\partial_p(pf)$.

The last two terms of eq.~\eqref{eq:azsquare} now give
\begin{equation}
 p^2(6 f^2-4 f\rho)=-2\partial_p(p^3 f^2).
 \label{eq:aztotal}
\end{equation}
For $\omega\ne0$, $f$ is finite at $p=0$ and falls as $p^{-4}$ at
large $p$. For $\omega=0$ the massless zero mode gives $f=O(1/p)$
at small $p$ and the static subtraction gives $f=O(1/p^2)$ at large
$p$. It follows that $p^3 f^2$ vanishes at both limits for every frequency.
Without the static subtraction $f$ is replaced by $f-2b_1/p^2$, and
$p^3f^2$ would behave as $4b_1^2/p$ at small $p$.
For large $P$ with $\omega\ne0$ the thermal bubble gives $f,\rho=O(T^4/(P^2)^2)$, and the frequency sum therefore converges. Since
$6f^2-4f\rho=\tfrac32(\rho-2f)^2-(\rho-2f)\rho-\tfrac12\rho^2$,
eq.~\eqref{eq:aztotal}
accounts for both the nonstatic and static cancellations in
eqs.~(H23) and (H26) of ref.~\cite{AZ1}.

Finally, the zero mode of $\si_P 1/(P^2)^2$ has no scale and vanishes in
dimensional regularization, and we may therefore drop $1-\dw$ in
the tadpole term after integration. We obtain
\begin{align}
 \si_P \frac{[\Delta\bar\Pi^{(T)}_{\mu\nu}(P)]^2}{(P^2)^2}
 ={}&\si_P [\Pi^{(T)}(P)]^2
 +4(d-1)\left(\si_Q\frac{1}{Q^2}\right)^2
 \si_P\frac{1}{(P^2)^2}+O(\e).
 \label{eq:az27}
\end{align}
This is eq.~(H27) of Arnold and Zhai~\cite{AZ1} in our notation.
The factor $d-1$
must be kept until the pole of the last sum-integral has been expanded.

\section{Radial equation for the one-loop self-energy}\label{sec:radial}
We now keep $d$ arbitrary and allow both bosonic and fermionic
bubbles. The momentum $K=(\omega,\mathbf k)$ is bosonic. The labels
$a,c=b,f$ specify the loop statistics. In $\si_{Q_a}$, $Q_0$ is an
even multiple of $\pi T$ for $a=b$ and an odd multiple for $a=f$.
We use the tadpoles and scalar bubbles~\cite{AZ2,DST}
\begin{equation}
 b_j=\si_{Q_b}\frac1{(Q^2)^j},\qquad
 f_j=\si_{Q_f}\frac1{(Q^2)^j},\qquad
 \Pi^a(K)=\si_{Q_a}\frac1{Q^2(Q+K)^2} .
\end{equation}
Here $j$ is the propagator power. The values of $b_j$ and $f_j$ are
given in \app{app:one}. We write $t_b=b_1$ and $t_f=f_1$ for the
tadpoles $t_a$. With $R=Q+K$ the one-loop functions are
\begin{align}
 \Pi^a_{\mu\nu}(K)&=\si_{Q_a}
 \frac{Q_\mu R_\nu+R_\mu Q_\nu-\delta_{\mu\nu}Q\cdot R}{Q^2R^2},\\
 \bar\Pi^a_{\mu\nu}(K)&=2t_a\delta_{\mu\nu}-
 \si_{Q_a}\frac{(2Q+K)_\mu(2Q+K)_\nu}{Q^2R^2}
 =\Pi^a\left(K^2\delta_{\mu\nu}-K_\mu K_\nu\right)-2\Pi^a_{\mu\nu},\label{ca}
\end{align}
so that $\Pi^b$ and $\bar\Pi^b_{\mu\nu}$ are $\Pi$ and
$\bar\Pi_{\mu\nu}$ of \csec{sec:az}, respectively.
We omit the spin, color and coupling factors in these definitions.
A shift of the loop momentum by $K$ gives
$K_\mu\Pi^a_{\mu\nu}=K_\mu\bar\Pi^a_{\mu\nu}=0$.

A spatial integration by parts at zero external momentum gives
$\bar\Pi^a_{00}(0)=2(d-1)t_a$ and $\bar\Pi^a_{ij}(0)=0$, so that
$\Pi^a_{00}(0)=-(d-1)t_a$ and $\Pi^a_{ij}(0)=0$. Following
refs.~\cite{AZ1,AZ2} we subtract this value for the static mode only,
and we write $\Delta\Pi^a_{\mu\nu}(K)=\Pi^a_{\mu\nu}(K)-\dw\Pi^a_{\mu\nu}(0)$
as in \csec{sec:az}. We define
\begin{equation}
 f_a=\frac{\Delta\Pi^a_{00}}{k^2}
      =\frac{\Pi^a_{00}+\dw(d-1)t_a}{k^2},\qquad
 \rho_a=\Pi^a-\frac{2(1-\dw)t_a}{K^2} ,
 \label{defY}
\end{equation}
so that $f_a$ gives the $00$ component and $\rho_a$ the trace,
$\Delta\Pi^a_{\mu\mu}=(d-1)K^2\rho_a/2$.
As in eq.~(H6) of ref.~\cite{AZ1}, rotational invariance and
$K_\mu\Delta\Pi^a_{\mu\nu}=0$ give
\begin{equation}
 \frac{\Delta\Pi^a_{\mu\nu}\Delta\Pi^c_{\mu\nu}}{(K^2)^2}
 =f_af_c+\frac1{d-1}\left(\frac{d-1}2\rho_a-f_a\right)
 \left(\frac{d-1}2\rho_c-f_c\right).
 \label{eq:contraction}
\end{equation}
The subtracted self-energy
$\Delta\bar\Pi^a_{\mu\nu}=\bar\Pi^a_{\mu\nu}-\dw\bar\Pi^a_{\mu\nu}(0)$
satisfies
$\Delta\bar\Pi^a_{\mu\nu}=\Pi^a(K^2\delta_{\mu\nu}-K_\mu K_\nu)
-2\Delta\Pi^a_{\mu\nu}$, so that
$\Delta\bar\Pi^a_{00}/k^2=\Pi^a-2f_a$, and $f$ of \csec{sec:az}
is therefore the thermal part of $f_b$.

\subsection{Integration at fixed frequency}
At fixed $\omega$ the equation we shall use is
\begin{equation}
 \left[k\partial_k+d-(d-3)\frac{k^2}{K^2}\right]f_a=\frac{d-1}{2}\rho_a .
 \label{eq:radial}
\end{equation}
It relates the $00$ component of the subtracted self-energy to its
trace. The condition $K_\mu\Delta\Pi^a_{\mu\nu}=0$ alone would leave
them as two independent functions of $k$.

To derive eq.~\eqref{eq:radial} we denote the signed frequencies of
the two lines by $m=Q_0$ and $m'=m+\omega$, so that
$K^2=k^2+(m-m')^2$. We use the spatial integrals
\begin{equation}
 T_m=\int_q\frac1{q^2+m^2},\qquad
 I_{mm'}=\int_q\frac1{(q^2+m^2)[(\mathbf q+\mathbf k)^2+m'^2]} .
\end{equation}
Before the static subtraction the contributions to $f_a$ and $\rho_a$
at this frequency are
\begin{equation}
 f_{mm'}=\frac{[k^2+(m+m')^2] I_{mm'}-T_m-T_{m'}}{2k^2},\qquad
 \rho_{mm'}=I_{mm'}-\frac{T_m+T_{m'}}{K^2} .
\end{equation}
Combining the two propagators with a Feynman parameter $x$ gives
\begin{equation}
 I_{mm'}=\frac{\Gamma(2-d/2)}{(4\pi)^{d/2}}
 \left(\frac{e^{\gE}\Lambda^2}{4\pi}\right)^\e
 \int_0^1\dd x\,\left[xm^2+(1-x)m'^2+x(1-x)k^2\right]^{d/2-2}.
\end{equation}
Here $\Gamma$ is the gamma function. Differentiating with respect to
$k$ and integrating a total derivative in $x$ by parts gives
\begin{align}
 k\partial_k I_{mm'}={}&\left[(d-3)
 \frac{k^4-(m^2-m'^2)^2}{[k^2+(m+m')^2]K^2}-1\right]I_{mm'}\nonumber\\
 &-(d-2)\frac{(k^2+m^2-m'^2) T_m+(k^2-m^2+m'^2) T_{m'}}
 {[k^2+(m+m')^2]K^2}.
\end{align}
The endpoint terms are tadpoles, and a tadpole with zero frequency
has no scale and vanishes. Substitution in the derivative of $f_{mm'}$
yields
\begin{equation}
 \left[k\partial_k+d-(d-3)\frac{k^2}{K^2}\right] f_{mm'}
 -\frac{d-1}{2}\rho_{mm'}
 =\frac{(d-2)\omega}{k^2K^2}(mT_m-m'T_{m'}).
 \label{eq:source}
\end{equation}
The right-hand side sums to zero by the shift $m\to m+\omega$.
We continue the sums from their domain of convergence. A cutoff
on $m$ alone introduces a surface term. The shift argument also
holds at chemical potential $\mu$ if both fermionic frequencies
are shifted by $-i\mu$.

At $\omega=0$ one has $k^2/K^2=1$, and the operator on the left is
$k\partial_k+3$ for every $d$. The change in $f_a$ is $(d-1)t_a/k^2$
and the change in $\rho_a$ is $2t_a/k^2$. Since
$(k\partial_k+3)k^{-2}=k^{-2}$, the same
equation holds for the subtracted functions, which proves
eq.~\eqref{eq:radial} for all the frequencies.

The integrating factor is $k^d(K^2)^{(3-d)/2}$. With $k^d(K^2)^{(3-d)/2}f_a\to0$
as $k\to0$, we obtain
\begin{equation}
 f_a(k,\omega)=\frac{d-1}{2}\int_0^1\dd z\,z^{d-1}
 \left(\frac{\omega^2+z^2 k^2}{\omega^2+k^2}\right)^{(3-d)/2}
 \rho_a(zk,\omega).
 \label{eq:inverse}
\end{equation}
For the static mode the weight is simply $z^2$, independent of $d$.
The possible homogeneous term would behave as $k^{-3}$ in this case
and is excluded by the small-$k$ behavior of the subtracted bubble.

\section{Reduction of the three-loop sum-integrals}\label{sec:weighted}
From eq.~\eqref{eq:contraction} and the radial
equation~\eqref{eq:radial} for $f_a$ and $f_c$ we obtain
\begin{align}
 \frac{(d-1)\Delta\Pi^a_{\mu\nu}\Delta\Pi^c_{\mu\nu}
 -\Delta\Pi^a_{\mu\mu}\Delta\Pi^c_{\nu\nu}}{(K^2)^2}
 &=d f_a f_c-\frac{d-1}2(f_a\rho_c+f_c\rho_a)\nonumber\\
 &=-k^{1-d}\partial_k(k^d f_a f_c)+2(d-3)\frac{k^2}{K^2} f_a f_c .
 \label{eq:local}
\end{align}
It follows that for a radial weight $W$,
\begin{align}
 &\int_k \frac{W}{(K^2)^2}\left[(d-1)\Delta\Pi^a_{\mu\nu}\Delta\Pi^c_{\mu\nu}
 -\Delta\Pi^a_{\mu\mu}\Delta\Pi^c_{\nu\nu}\right]\nonumber\\
 &\hspace{17mm}=\int_k \left[k\partial_k W+2(d-3)\frac{k^2}{K^2}W\right]f_a f_c .
 \label{eq:weighted}
\end{align}
Here $k^d W f_a f_c$ must vanish at both ends, and we apply this relation
to differences of bubbles or to the thermal parts after vacuum subtraction.
The vacuum part separately obeys the radial equation, since the vacuum
part of $\Pi^a_{\mu\nu}$ is proportional to
$(K^2)^{(d-3)/2}(K^2\delta_{\mu\nu}-K_\mu K_\nu)$. It cannot in general be
discarded when applying eq.~\eqref{eq:weighted} to the individual integrals.

\subsection{Difference of bosonic and fermionic bubbles}
\begin{figure}[tbp]
  \centering
  \begingroup
  \newcommand{\pl}[1]{(#1)}
  \setlength{\tabcolsep}{2pt}
  \begin{tabular}{@{}ccc@{\hspace{16pt}}ccc@{}}
    \includegraphics{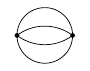}&\includegraphics{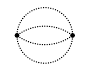}&\includegraphics{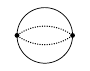}&
    \includegraphics{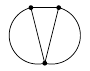}&\includegraphics{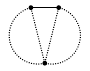}&\includegraphics{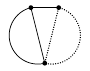}\\
    \pl{a}&\pl{b}&\pl{c}&\pl{d}&\pl{e}&\pl{f}
  \end{tabular}
  \endgroup
  \caption{The basketball (a)--(c) and spectacles (d)--(f) diagrams
  for $ac=bb,ff,bf$, in that order. Solid and dotted lines carry bosonic
  and fermionic Matsubara frequencies, respectively. In (d)--(f) the
  horizontal line contributes $1/(K^2)^\alpha$ in eq.~\eqref{eq:hdef}.}
  \label{fig:three-loop-topologies}
\end{figure}

The basketballs $\si_K \Pi^a\Pi^c$ are $I_{\rm ball}^{ac}$
in refs.~\cite{AZ2,DST}. We now use $Q$ and $R$ for independent
loop momenta. For a common propagator of power $\alpha$ we define
\begin{equation}
 H^{ac}(\alpha)=\si_{K,Q_a,R_c}
 \frac{(Q\cdot R)^2}
 {(K^2)^\alpha Q^2(Q+K)^2 R^2(R+K)^2}.\label{eq:hdef}
\end{equation}
In refs.~\cite{DST,ADST}, $H_4=H^{ff}(2)$, $H_5=H^{bb}(2)$ and
$H_6=H^{bf}(2)$,
while Schr\"oder's $\cM_{2,-2}$ equals $4H_5+2b_1^2 b_2$~\cite{Schroder}.
Figure~\ref{fig:three-loop-topologies} uses the line conventions of ref.~\cite{AZ2}.

We also need the static integral
\begin{equation}
 A^a(\alpha)=-\si_{K,Q_a}
 \frac{\dw\,Q_0^2}{(K^2)^\alpha Q^2(Q+K)^2}.
 \label{eq:staticmaster}
\end{equation}

To reduce the numerator, we use
\begin{equation}
 4\si_{Q_a}\frac{Q_\mu Q_\nu}{Q^2(Q+K)^2}
 =2t_a\delta_{\mu\nu}+K_\mu K_\nu \Pi^a-\bar\Pi^a_{\mu\nu}
\end{equation}
and the corresponding identity for $R$. Using
$K_\mu\bar\Pi^a_{\mu\nu}=0$ and
$\bar\Pi^a_{\mu\mu}=K^2 \Pi^a+2(d-1)t_a$ gives
\begin{equation}
 16H^{ac}(\alpha)=\si_K\frac{\Pi^a\Pi^c}{(K^2)^{\alpha-2}}
 +4(3-d)t_at_c b_\alpha
 +\si_K\frac{\bar\Pi^a_{\mu\nu}\bar\Pi^c_{\mu\nu}}{(K^2)^\alpha}.
 \label{eq:square}
\end{equation}
For the subtracted self-energies the last integrand follows from
eqs.~\eqref{ca} and \eqref{defY},
\begin{align}
 \frac{\Delta\bar\Pi^a_{\mu\nu}\Delta\bar\Pi^c_{\mu\nu}}{(K^2)^2}
 ={}&\Pi^a\Pi^c+4(d-1)(1-\dw)\frac{t_at_c}{(K^2)^2}\nonumber\\
 &+\frac{4}{(K^2)^2}\left[\Delta\Pi^a_{\mu\nu}\Delta\Pi^c_{\mu\nu}
 -\frac{\Delta\Pi^a_{\mu\mu}\Delta\Pi^c_{\nu\nu}}{d-1}\right].
 \label{eq:subsquare}
\end{align}
We now take the difference of the bosonic and fermionic bubbles in
both loops, which gives the combination
$H^{bb}(\alpha)+H^{ff}(\alpha)-2H^{bf}(\alpha)$.
Equation~\eqref{eq:weighted} with $W=(K^2)^{2-\alpha}$ then applies to
the square bracket,
and the static subtraction must still be restored. The square of
$\bar\Pi^a_{00}(0)$ multiplies an integral that has no scale and
vanishes, and the cross term
follows from
$\si_K\dw\bar\Pi^a_{00}(K)/(K^2)^\alpha=4A^a(\alpha)$.
Its contribution to the right hand side of eq.~\eqref{eq:square}
is $16(d-1)(b_1-f_1)[A^b(\alpha)-A^f(\alpha)]$. Combining the terms we find
\begin{align}
 &H^{bb}(\alpha)+H^{ff}(\alpha)-2H^{bf}(\alpha)=
 \frac18\si_K\frac{(\Pi^b-\Pi^f)^2}{(K^2)^{\alpha-2}}
 +\frac{(b_1-f_1)^2 b_\alpha}2\nonumber\\
 &\hspace{12mm}+(d-1)(b_1-f_1)\left[A^b(\alpha)-A^f(\alpha)\right]
 +\frac{d-1-\alpha}{2(d-1)}\si_K
 \frac{(\Delta\Pi^b_{00}-\Delta\Pi^f_{00})^2}{k^2(K^2)^{\alpha-1}} .
 \label{eq:main}
\end{align}
Only the last sum-integral contains the longitudinal component
$\Delta\Pi^a_{00}=k^2f_a$, which is given by eq.~\eqref{eq:inverse},
and we refer to it as the longitudinal integral. Its coefficient vanishes
at $\alpha=d-1=2-2\e$. Since $b_\alpha$ has a pole at
$\alpha=2-\e$, the Laurent series along $\alpha=2-2\e$ cannot be
used for $\alpha=2$.

\subsection{Convergence near \texorpdfstring{$\alpha=2$}{alpha = 2}}
For $\omega\ne0$ the difference $f_b-f_f$ is finite at $k=0$. At large $K$ the
vacuum terms cancel, and the transform in \csec{sec:moment} gives
$f_b-f_f=O(T^4/K^4)$ at $d=3$.
For the static mode the subtraction gives $f_b-f_f=O(k^{-2})$ at large
$k$. At small $k$ the bosonic zero mode gives $f_b-f_f=O(k^{d-4})$
and the nonzero modes are regular. The radial measure times
$(f_b-f_f)^2/(K^2)^{\alpha-2}$ in the static integral therefore behaves as
$k^{3d-5-2\alpha}$ at zero and $k^{d-1-2\alpha}$ at infinity,
so that the integral converges in a neighborhood of $d=3$,
$\alpha=2$. At $\alpha=3$ the small-$k$ power at $d=3$ is
$k^{-2}$, so this argument does not extend to three powers of the
common propagator. The remaining scalar integrals in eq.~\eqref{eq:main}
are understood by dimensional and analytic continuation.

At $\alpha=2$ we have
\begin{align}
 &H_4+H_5-2H_6=\frac18\left(I_{\rm ball}^{bb}+I_{\rm ball}^{ff}
 -2I_{\rm ball}^{bf}\right)+\frac{(b_1-f_1)^2 b_2}2\nonumber\\
 &\hspace{12mm}+(d-1)(b_1-f_1)\left[A^b(2)-A^f(2)\right]
 -\frac{\e}{2(1-\e)}\si_K
 \frac{(\Delta\Pi^b_{00}-\Delta\Pi^f_{00})^2}{k^2K^2} .
 \label{eq:physical}
\end{align}
In particular, the longitudinal integral is needed only at $d=3$ for
the coefficient of $\epsilon$. The static cross term at $\epsilon=0$ is
$-\frac92(T^2/12)^2/(4\pi)^2$.

The relation to the coordinate-space calculation is most direct
for a single bosonic bubble. In eqs.~(4.12)--(4.16) of
ref.~\cite{Schroder} the functions $\widetilde\Pi_A$ and
$\widetilde\Pi_B$ are $\rho_b^{(T)}$ and $\rho_b^{(T)}-2f_b^{(T)}$
when the vacuum parts are removed.
Equation~\eqref{eq:local} gives
\begin{equation}
 \int_k\frac{d\,\widetilde\Pi_B^2-2\widetilde\Pi_B\widetilde\Pi_A
 -(d-2)\widetilde\Pi_A^2}{(K^2)^{\alpha-2}}
 =8(d-1-\alpha)\int_k\frac{k^2\,(f_b^{(T)})^2}{(K^2)^{\alpha-1}}
 \label{eq:schweighted}
\end{equation}
when the surface term vanishes. The cancellation in
ref.~\cite{Schroder} follows for $d=3$ and $\alpha=2$.

\section{Hard contribution to the free energy}\label{sec:individual}
We denote the sum of the vacuum diagrams with $j+1$ loops before
coupling renormalization by $\cF_j^{\rm hard}$.

\subsection{Field content and coupling}
For $SU(N_c)$ the adjoint Casimir and dimension are $C_A=N_c$ and
$d_A=N_c^2-1$. The fundamental generators satisfy
$\mathrm{Tr}\,t^at^b=\delta^{ab}/2$. Both theories follow by reducing
$\cN=1$ SYM theory from $\cD=2\cN+2$ to four space-time dimensions. In Minkowski space and general covariant
gauge the Lagrangian is~\cite{BSS,VM}
\begin{equation}
 \mathcal L_{{\rm SYM}_{1,\mathcal D}}={\rm Tr}\left[-\frac12G_{MN}G^{MN}
 +2i\bar\psi\Gamma^MD_M\psi-\frac1\xi(\partial^MA_M)^2
 -2\bar c\,\partial^MD_Mc\right],
 \label{eq:lagD}
\end{equation}
where $M,N=0,\ldots,\cD-1$, $A_M=A_M^at^a$ is the gauge field,
$G_{MN}=\partial_MA_N-\partial_NA_M-ig[A_M,A_N]$ is the field strength
and $D_M=\partial_M-ig[A_M,\cdot\,]$ is the adjoint covariant derivative.
Here $\psi$ is an adjoint fermion, $\Gamma^M$ are the Dirac matrices in $\cD$ dimensions,
$c$ and $\bar c$ are the ghost and antighost, and $\xi$ is the gauge parameter.

We take $\cD=4$ or $6$. The four-dimensional theory contains $\cN$
adjoint Majorana fermions and $2(\cN-1)$ real adjoint scalars.
In the hard vacuum diagrams we sum over all $\cD$ components of the
gauge field. The number of physical polarizations is $\cD-2$. The
spinor trace gives the same factor after summing over the $\cN$
fermions and including a factor of one half for each Majorana
loop~\cite{DST,TD}. In \csec{sec:mEtwoloop} and \app{app:selfenergy}
we use $\mathrm{Tr}\,1=4$ in spinor space and include the factor
of one half in the number of flavors.

For $\cN=2$, the four-dimensional theory has two Majorana fermions
$\psi_i$ and a scalar and pseudoscalar $\Phi_I=(X,Y)$. With
$\mu,\nu=0,\ldots,3$ and $i,j,I,J=1,2$, the Lagrangian is~\cite{TD}
\bqa\nonumber
{\cal L}_{\cN=2}&=&{\rm Tr}\bigg[-{1\over2}G_{\mu\nu}G^{\mu\nu}+(D_\mu\Phi_I)(D^\mu\Phi_I)
\\* \nonumber&&\hspace{0.5cm}
+i\bar\psi_i{\not\!\!D}\psi_i-{1\over2}g^2\left(i[\Phi_I,\Phi_J]\right)^2
-ig\bar\psi_i\left[\alpha_{ij}X+i\beta_{ij}\gamma_5Y,\psi_j\right]\bigg]
\\*&&
+{\cal L}_{\rm gf}+{\cal L}_{\rm gh}+\Delta{\cal L}_{\cN=2}\;,
\label{lagN2}
\eqa
where $\not\!\!D=\gamma^\mu D_\mu$, $\gamma_5$ is the chirality
matrix and the Yukawa matrices are $\alpha=-\beta=i\sigma_2$ with
$\sigma_2$ the second Pauli matrix. The gauge-fixing and ghost terms
$\mathcal L_{\rm gf}$ and $\mathcal L_{\rm gh}$ follow from
eq.~\eqref{eq:lagD}, and the last term contains the counterterms.
The normalization of the Majorana fields absorbs the factor of two
in eq.~\eqref{eq:lagD}~\cite{ADST,TD}. For $\cN=1$, there is a single
Majorana fermion and the terms with $X$ and $Y$ are absent.

In RDR, the loop momenta have $d+1$ components, while the gauge field
and the Dirac matrices are those of $\cD$ dimensions. We use modified
minimal subtraction with dimensional reduction ($\DRb$) and write
$\lambda(\Lambda)=g^2(\Lambda)C_A$. We define
\begin{equation}
 x=\frac{\lambda(\Lambda)}{\pi^2},\qquad L=\ln\frac{\Lambda}{4\pi T}.
\end{equation}
For $\cN$ adjoint Majorana fermions and $2(\cN-1)$ real adjoint
scalars, the one-loop coefficient of the beta function is
$\beta_0/C_A=11/3-2\cN/3-2(\cN-1)/6=4-\cN$~\cite{Jones,Seiberg:1988ur}. With the measure
of \csec{sec:az}, the bare coupling $\lambda_B$ therefore satisfies
\begin{align}
 \lambda_0\equiv\Lambda^{-2\e}\lambda_B
 &=\lambda\left[1-\frac{(4-\cN)\lambda}{(4\pi)^2\e}
 +O(\lambda^2)\right],&
 \Lambda\frac{\dd x}{\dd\Lambda}&=-\frac{4-\cN}{8}x^2+O(x^3),
 \label{eq:bare}
\end{align}
where the second equation gives the running of the coupling at $\e=0$.

\begin{figure}[tbp]
\centering
\includegraphics{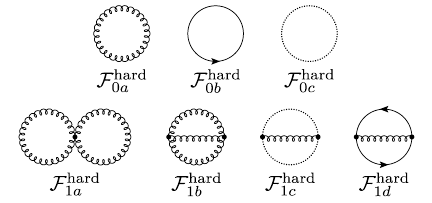}\\[3mm]
\includegraphics{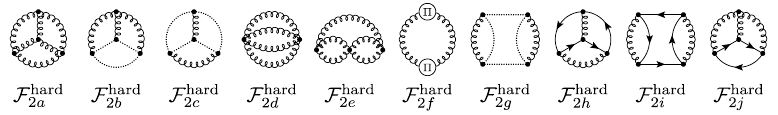}
\caption{Vacuum diagrams of $\cN=1$ SYM theory in $\cD$ dimensions
through three loops. Spiral, solid and dotted lines denote gauge
fields, fermions and ghosts, respectively. The circle with $\Pi$ is
the one-loop gauge-field self-energy, including the four-gluon tadpole.
The subscripts give the loop order minus one and a diagram label.}
\label{fig:hard}
\end{figure}

\subsection{Vacuum diagrams}
We calculate the diagrams in figure~\ref{fig:hard} in strict
perturbation theory with massless propagators. We denote derivatives
of $b_j$ and $f_j$ with respect to $j$ by primes. At one and two
loops we obtain~\cite{VM,DST}
\begin{align}
 \cF_0^{\rm hard}&=\frac12d_A(\cD-2)(f_0'-b_0'),\\
 \cF_1^{\rm hard}&=d_A\lambda_0\frac{(\cD-2)^2}{4}\bmf^2 ,
 \label{eq:f1hard}
\end{align}
where $b_0'$ and $f_0'$ are the derivatives of $b_j$ and $f_j$ with
respect to $j$ at $j=0$, with $b_0'=\pi^2T^4/45$ and
$f_0'=-7\pi^2T^4/360$ at $\e=0$.
Denoting the ideal-gas free energy by $\cF_{\rm ideal}$ and the
coefficient of $\e$ in $8(b_1-f_1)/T^2$ by $B$, we obtain
\begin{align}
 \cF_{\rm ideal}&=-\frac{d_A\cN\pi^2T^4}{24},&
 \frac{\cF_1^{\rm hard}}{\cF_{\rm ideal}}
 &=-\frac{3\cN}{8}\frac{\lambda_0}{\pi^2}
  [1+2\e B+O(\e^2)] , \label{eq:fideal}
\end{align}
where
\begin{equation}
 B=2\left(1+L+\zone-\frac13\ln2\right).\label{eq:B}
\end{equation}
Here $\zeta$ is the Riemann zeta function and $\zeta'$ its derivative.
The term of order $\e$ is needed, since the counterterm in
eq.~\eqref{eq:bare} has a pole in $\e$.

\subsection{Three-loop sum-integrals}\label{sec:hard}
Since the numbers of bosonic and fermionic degrees of freedom are
equal, only $H_4+H_5-2H_6$ occurs. We can take the difference of
the two bubbles before the last integration. The basketball
sum-integrals of refs.~\cite{AZ1,AZ2,DST} give
\begin{align}
 \Ibsum={}&\pref\lfac\nonumber\\
 &\times\left[\frac9\e+72\,\zone-18\,\zthree-\frac{114}{5}\ln2+54+O(\e)\right].
 \label{eq:ballanswer}
\end{align}
Since $f_1=(2^{2-d}-1)b_1$, \app{app:one} gives
\begin{align}
 \bmf^2 b_2&=\frac94\,\pref\lfac
 \left[\frac1\e+4+4\,\zone+2\gE-\frac43\ln2+O(\e)\right].
\end{align}
Adding the static term $-\frac92(T^2/12)^2/(4\pi)^2$ of
eq.~\eqref{eq:physical}, we obtain
\begin{align}
 H_4+H_5-2H_6={}&\pref\lfac\nonumber\\
 &\times\left[\frac9{4\e}+\frac{27}2\,\zone-\frac94\,\zthree
 +\frac94\gE-\frac{87}{20}\ln2+\frac{27}4+O(\e)\right],
 \label{eq:hanswer}
\end{align}
which agrees with the same combination of the three integrals
calculated separately in refs.~\cite{AZ2,DST}.

The only other sum-integral with a numerator is $H_3$ of
refs.~\cite{AZ2,DST}. In the notation of eq.~\eqref{eq:hdef}, the
common line is now fermionic, $\alpha=1$, $Q$ and $R$ are bosonic
and the numerator is $Q\cdot R$. Equation~(4.15) of ref.~\cite{AZ2}
relates $H_3$ to the finite integral $I_3$ defined in their
eq.~(4.13). Since the massless sunset sum-integral vanishes, we have
\begin{align}
 4H_3&=\Iball{bf}+\bmf^2 f_2+I_3,\label{eq:h3}\\
 I_3&=\pref\left[\frac92\left(1+\gE-2\,\zone+\zthree\right)
 +\frac{117}{10}\ln2+O(\e)\right],
\end{align}
where the second line is their eq.~(4.23).

Collecting the three-loop diagrams of refs.~\cite{DST,ADST,TD}, we find
for both theories
\begin{align}
 \frac{\cF_2^{\rm hard}}{d_A\lambda^2(\mathcal D-2)^2}
 ={}&-\left(H_4+H_5-2H_6\right)-\frac18\left(\Ibsum\right)
 -\frac{\mathcal D-4}{4}\bmf^2 b_2\nonumber\\
 &+\frac{\mathcal D-2}{8}\left[\Iball{bf}-4H_3+2\bmf^2 f_2\right].
 \label{eq:symshort}
\end{align}
By eq.~\eqref{eq:h3}, the last square bracket is equal to
$\bmf^2 f_2-I_3$.
Inserting eq.~\eqref{eq:physical}, we obtain
\begin{align}
 &\frac{\cF_2^{\rm hard}}{d_A\lambda^2(\mathcal D-2)^2}
 =-\frac14\left(\Ibsum\right)
 -(d-1)\bmf\left[A^b(2)-A^f(2)\right]\nonumber\\
 &\hspace{12mm}+\frac{\e}{2(1-\e)}\si_K
 \frac{(\Delta\Pi^b_{00}-\Delta\Pi^f_{00})^2}{k^2K^2}
 +\frac{\mathcal D-2}{8}\left[\bmf^2(f_2-2b_2)-I_3\right].
 \label{eq:symresult}
\end{align}
The integrals $H_4$, $H_5$ and $H_6$ are no
longer needed, and $H_3$ enters only through $I_3$. Using
$f_2-b_2=4\ln2/(4\pi)^2+O(\e)$, we find
\begin{align}
 \frac{\cF_2^{\rm hard}}{d_A\lambda^2(\mathcal D-2)^2}
 ={}&\pref\lfac\bigg[
 {-}\frac{9}{4\e}-18\,\zone+\frac92\,\zthree+\frac{57}{10}\ln2-9\nonumber\\
 &-(\mathcal D-2)\left(\frac{9}{32\e}+\frac98\gE+\frac9{16}\,\zthree
 -\frac{3}{80}\ln2+\frac{27}{16}\right)+O(\e)\bigg],
 \label{eq:symseries}
\end{align}
where we have replaced $\lambda_0$ by $\lambda$ in the three-loop
diagrams. For $\cD=6$, eq.~\eqref{eq:symseries} agrees with the
three-loop hard contribution of ref.~\cite{TD}. The hard contribution
does not depend on the treatment of the soft modes.

\paragraph{Convergence of the longitudinal integral.}\label{sec:moment}
For completeness, we give the large-momentum estimate used in
\csec{sec:weighted}. Let $n=|\omega|/(2\pi T)$, $q=k/(2\pi T)$
and $\rb=2\pi Tr$. At $d=3$, the difference of the two sums over
internal frequencies gives $\coth\rb-1/\sinh\rb=\tanh(\rb/2)$.
After the tadpole and static subtractions, the function in
eq.~\eqref{eq:gomega} becomes
\begin{equation}
 g_n(\rb)=e^{-n\rb}[\tanh(\rb/2)-(1-\delta_{n,0})\rb/2] .
\end{equation}
For the differences $\rho_b-\rho_f$ and $f_b-f_f$, the inverse Fourier
transform and the solution of the radial equation give
\begin{align}
 8\pi^2(\rho_b-\rho_f)&=\ii\dd\rb\,g_n(\rb)j_0(q\rb),&
 8\pi^2(f_b-f_f)&=\ii\dd\rb\,g_n(\rb)\frac{j_1(q\rb)}{q\rb} .
 \label{eq:momenttransforms}
\end{align}
At nonzero frequency, the bracket in $g_n$ starts at order $\rb^3$,
and the two transforms then decrease as $(q^2+n^2)^{-2}$ at large
external momentum. The value of the last sum-integral in
eq.~\eqref{eq:physical} is therefore not needed for the finite part
of the free energy.

\section{Parameters of the effective theory}\label{sec:matching}
To calculate the free energy through order $\lambda^{5/2}$ we
determine the couplings of the effective theory at tree level and
its mass parameters through two loops.

\subsection{Electrostatic SYM}
After integrating out the scale $T$, we obtain an effective theory in
three dimensions for the static bosonic
fields~\cite{Ginsparg,AP,BN,KLRS95}.
We denote the coefficient of the unit operator by $f_E$ and the
free energy density of the effective theory by $f_M$. Through the
order considered here, the free energy is
\begin{equation}
 \cF=T(f_E+f_M).
 \label{eq:factorization}
\end{equation}
We take the factorization scale, which separates the scales $T$ and
$\sqrt{\lambda}T$, to be equal to the renormalization scale $\Lambda$.

The fields of the effective theory are the spatial gauge field $A_i$,
the timelike component $A_0$ and the remaining components $\Phi_I$ of
the gauge field in $\cD$ dimensions. The number of fields $\Phi_I$ is
\begin{equation}
 n_s=\cD-1-d=2(\cN-1)+2\e ,
 \label{eq:nsdef}
\end{equation}
where the first term is the number of physical scalars and the second
term is the number of extra components of the gauge field in RDR. The
effective theory is electrostatic SYM (ESYM)~\cite{ADST,TD}, with the
Lagrangian
\bqa\nonumber
{\cal L}_{\rm ESYM}&=&{1\over2}{\rm Tr}\left[G_{ij}^2\right]+{\rm Tr}\left[(D_iA_0)^2\right]
\\* \nonumber&&
+{\rm Tr}\left[(D_i\Phi_I)^2\right]+m_E^2{\rm Tr}\left[A_0^2\right]+M^2{\rm Tr}\left[\Phi_I^2\right]
\\* \nonumber&&
+h_E{\rm Tr}\left[(i[A_0,\Phi_I])^2\right]+{1\over2}g_3^2{\rm Tr}\left[(i[\Phi_I,\Phi_J])^2\right]
\\*&&
+{\cal L}_{\rm gf}+{\cal L}_{\rm gh}+\delta{\cal L}_{\rm ESYM}\;,
\label{lagesym}
\eqa
where $I,J=1,\ldots,n_s$. Here $m_E^2$ and $M^2$ are the mass
parameters of $A_0$ and $\Phi_I$, respectively. The gauge coupling
$g_E$ enters $D_i=\partial_i-ig_E[A_i,\cdot\,]$ and the field
strength $G_{ij}$. The quartic couplings are $h_E$ and $g_3^2$.
The gauge-fixing and ghost terms are $\mathcal L_{\rm gf}$ and
$\mathcal L_{\rm gh}$. The term
$\delta{\cal L}_{\rm ESYM}$ contains all other local operators that
respect the symmetries, including the quartic terms in $A_0$ that are
generated by the hard scale. To the order needed here, the three
couplings in eq.~\eqref{lagesym} are given by their tree-level values,
\begin{equation}
 g_E^2=g_3^2=h_E=g^2T . \label{gE}
\end{equation}
Corrections to these couplings first contribute to the free energy at
order $\lambda^3$. The mass parameters $m_E^2$ and $M^2$, on the other
hand, are needed to next-to-leading order in $\lambda$, since the
one-loop free energy of the effective theory is proportional to the
third power of the masses.

\begin{figure}[tbp]
\centering
\includegraphics{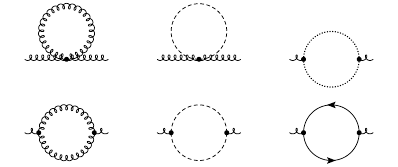}\\[4mm]
\includegraphics{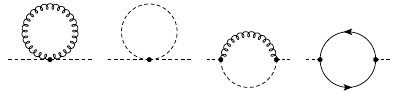}
\caption{One-loop gluon (top) and scalar (bottom) self-energy diagrams
in $\cN=2$ SYM theory. Spiral, solid, dashed and dotted lines denote
gluons, Majorana fermions, scalars and ghosts, respectively.}
\label{fig:SE}
\end{figure}

\subsection{Matching of the mass parameters}
\begin{figure}[tp]
\centering
\includegraphics{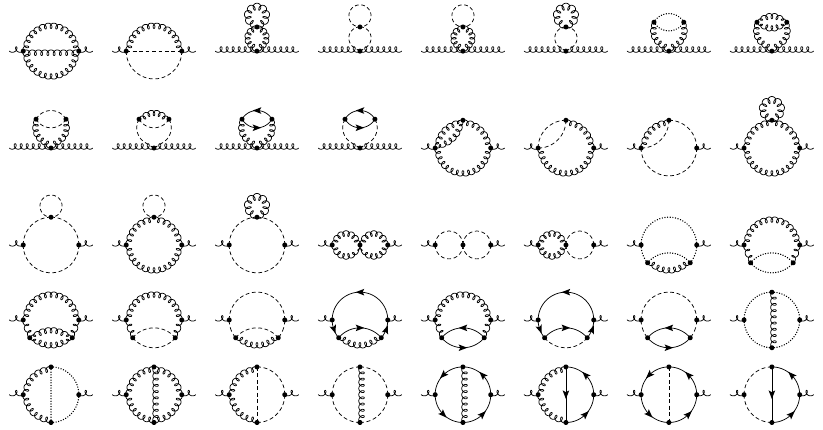}\\[4mm]
\includegraphics{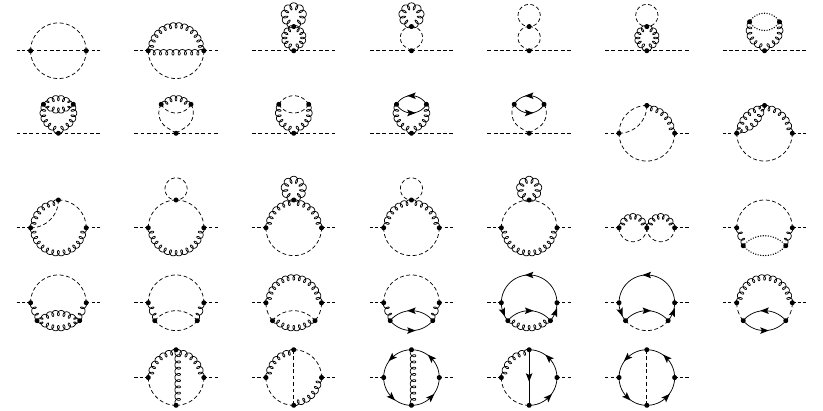}
\caption{Two-loop gluon (top) and scalar (bottom) self-energy diagrams
in $\cN=2$ SYM theory, drawn as in figure~\ref{fig:SE}. Mirror-image
diagrams are not shown separately.}
\label{fig:SE2}
\end{figure}

The mass parameters are the hard contributions to the squared screening
masses of $A_0$ and $\Phi_I$. For static momentum $(0,\mathbf k)$ we
denote the self-energies by $\Pi_{00}(k^2)$ and $\Sigma(k^2)$,
respectively. Both are diagonal in color and include the couplings and
group factors. The screening mass is given by the
pole of the static propagator, which is the solution of
$k^2+\Pi_{00}(k^2)=0$, and correspondingly for the scalars. We
determine the mass parameters by matching the screening masses in the
full theory and in the effective theory in strict perturbation
theory~\cite{BN}, where the mass terms of the effective theory are
treated as perturbations and the self-energies are expanded in powers
of $k^2$. The self-energies of the effective theory then
vanish, since the loop integrals have no scale. Denoting the number of
loops by a superscript
and the derivative with respect to $k^2$ by a prime, we obtain
\begin{align}
 m_E^2&=\Pi_{00}^{(1)}(0)+\Pi_{00}^{(2)}(0)
       -\Pi_{00}^{(1)}(0)\Pi_{00}^{(1)\prime}(0),\label{eq:mEmatch}\\
 M^2&=\Sigma^{(1)}(0)+\Sigma^{(2)}(0)
       -\Sigma^{(1)}(0)\Sigma^{(1)\prime}(0). \label{eq:Mmatch}
\end{align}
The self-energy diagrams of the full theory for $\cN=2$ are shown in
figure~\ref{fig:SE} at one loop and in figure~\ref{fig:SE2} at two
loops. We reduce them to the sum-integrals $b_j$ and $f_j$ using
FeynArts and FeynCalc~\cite{FA,FC,FC10}.

\subsection{Electric mass parameter}\label{sec:mEtwoloop}
The electric mass parameter can be calculated directly from the
Lagrangian~\eqref{eq:lagD} in $\cD$ dimensions. In
\app{app:selfenergy}, we give the self-energy for a
gauge field with $\cD$ components, with $\mathrm{Tr}\,1=4$ in spinor
space. In this convention, $T_F$ is the index of the fermion
representation summed over Dirac flavors, $C_F$ is its quadratic
Casimir and $d_F$ is its dimension summed over flavors. For $\cN$
adjoint Majorana fermions, we have
\begin{equation}
 T_F=\frac{\cN}{2}C_A,\qquad C_F=C_A,\qquad
 d_F=\frac{\cN}{2}d_A,\qquad \cD-2=2\cN ,
 \label{eq:adjsub}
\end{equation}
where the factor of one half for a Majorana fermion is included in the
number of flavors. Since the index of the gauge field runs over all
$\cD$ components, the diagrams with a scalar exchanged between fermions
are included in the diagrams with a gauge-field line.

The one-loop result is
\begin{equation}
 \Pi_{00}^{(1)}(0)=2\cN\lambda_0(d-1)(b_1-f_1). \label{eq:masses}
\end{equation}
In eq.~\eqref{eq:mEcomb}, the last term divided by
$\Pi_{00}^{(1)}(0)$ gives $2\cN\lambda_0(d-3)f_2/(d-1)$.
The coefficient of $\lambda_0 f_2$ in the relative correction is
therefore $\cN[2(d-3)/(d-1)-(d-1)/3]$, and the coefficients of
$\lambda_0 b_2$ and $\lambda_0 f_2$ add up to $4-\cN$ for any $d$.
Through two loops, we obtain
\begin{align}
 m_E^2={}&2\cN\lambda_0(d-1)\bmf
 \bigg\{1+\lambda_0\bigg[(4-\cN)b_2\nonumber\\[-1mm]
 &\hspace{21mm}+\cN\left(\frac{2(d-3)}{d-1}
 -\frac{d-1}{3}\right)(f_2-b_2)\bigg]\bigg\}.
 \label{eq:commonE}
\end{align}
The difference $f_2-b_2$ is finite, and the pole in the term
proportional to $4-\cN$ is cancelled by the coupling counterterm in
eq.~\eqref{eq:bare}. For
$\cN=2$, the term of order $\lambda_0^2$ is
\begin{equation}
 \frac83\lambda_0^2\bmf
 \left[(d^2-5d+16)b_2-(d^2-8d+19)f_2\right].
 \label{eq:componentE}
\end{equation}
The same expression is obtained by adding the diagrams of the
four-dimensional theory in
figures~\ref{fig:SE} and~\ref{fig:SE2}.

\subsection{Scalar mass parameter}
At zero external momentum, the one-loop diagrams for a component of
the gauge field outside the $d+1$ dimensions of the loop momenta
reduce to tadpole sum-integrals. Their sum is
$2\cN\lambda_0(b_1-f_1)$. For the timelike component, the
numerator also contains $Q_0^2$. Using
$\si_Q Q_0^2/(Q^2)^2=(2-d)b_1/2$ and the corresponding identity for
fermions, we obtain the additional factor $d-1$ in
eq.~\eqref{eq:masses}. The scalar mass parameter is needed at two
loops only for the physical scalars of the $\cN=2$ theory. Adding the
diagrams in figures~\ref{fig:SE} and~\ref{fig:SE2} in general covariant
gauge, we obtain
\begin{align}
 \Sigma^{(1)}(0)&=4\lambda_0\bmf,\nonumber\\
 \Sigma^{(1)\prime}(0)&=\lambda_0[(\xi-3)b_2+2 f_2],\nonumber\\
 \Sigma^{(2)}(0)&=4\lambda_0^2\bmf[(\xi-3)b_2+4 f_2].
 \label{eq:scalarGraphs}
\end{align}
The terms proportional to $b_2$ cancel in eq.~\eqref{eq:Mmatch}, and we
obtain
\begin{equation}
 M^2=4\lambda_0\bmf(1+2\lambda_0 f_2)\qquad(\cN=2),
 \label{eq:componentM}
\end{equation}
which is independent of the gauge parameter $\xi$ for any $d$.

\subsection{Renormalized mass parameters}
We denote the mass parameters at leading order in $\lambda$ and at
$\e=0$ by $m_{E0}$ and $M_0$,
\begin{equation}
 m_{E0}^2=\frac{\cN}{2}\lambda T^2,\qquad
 M_0^2=\frac{\cN}{4}\lambda T^2 .
 \label{eq:leading}
\end{equation}
Using the sum-integrals in \app{app:one} and renormalizing the
coupling, we obtain
\begin{align}
 \frac{m_E^2}{m_{E0}^2}
 &=1+\e(B-1)+\frac{\lambda}{(4\pi)^2}
 \left[2(4-\cN)(L+\gE)-\frac{8\cN}{3}\ln2\right],\label{eq:emass}\\
 \frac{M^2}{M_0^2}
 &=1+\e B+\frac{\lambda}{(4\pi)^2}
 \left[4(L+\gE)+8\ln2\right]\qquad(\cN=2),
 \label{eq:smass}
\end{align}
where we have omitted terms of relative order $\e^2$, $\e\lambda$ and
$\lambda^2$. The terms of order $\e$ are needed in the counterterm of
the unit operator, which has a pole in $\e$. The terms of order
$\lambda^2 T^2$, which we denote by $\Delta m_E^2$
and $\Delta M^2$, are needed in the one-loop contribution to $f_M$.
For $\cN=1$, the mass parameter $M_0$ appears
only in the contribution of the $2\e$ extra components.

\section{Soft contribution to the free energy}\label{sec:soft}
We denote the sum of the $j$-loop vacuum diagrams of ESYM by $f_{M,j}$
and the counterterm of the unit operator by $\delta f_E$.
For the couplings in eq.~\eqref{gE} the soft contribution is $Tf_M$,
where $f_M=f_{M,1}+(f_{M,2}+\delta f_E)+f_{M,3}+\cdots$.

\subsection{One and two loops}
\begin{figure}[tbp]
\centering
\includegraphics{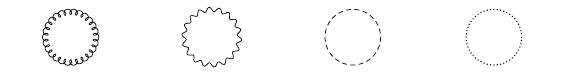}\\[3mm]
\includegraphics{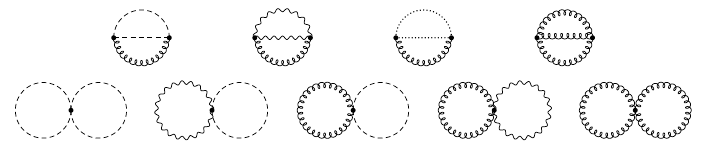}
\caption{Vacuum diagrams of ESYM at one loop (top) and two loops
(bottom). Spiral, wavy, dashed and dotted lines denote $A_i$, $A_0$,
$\Phi_I$ and ghosts, respectively. Diagrams with a bridge vanish after
the sum over color indices and are not shown.}
\label{fig:soft2}
\end{figure}

The vacuum diagrams of ESYM at one and two loops are shown in
figure~\ref{fig:soft2}. The integrals $I_n$ and $J_n$ are defined in
eqs.~\eqref{in} and~\eqref{jn}. The massless gauge and ghost fields
give zero at one loop in dimensional regularization. Using
eq.~\eqref{I0p}, we obtain
\begin{equation}
 f_{M,1}=-\frac{d_A}{12\pi}(m_E^3+n_s M^3)+O(\e).
 \label{eq:soft1}
\end{equation}
The sum of the two-loop diagrams is~\cite{TD}
\bqa
f_{M,2}&=&d_AC_A\biggl\{g_E^2\left[{1\over4}I_1^2(m_E^2)+m_E^2J_1(m_E^2)\right]
\nonumber\\*&&
+n_sg_E^2\left[{1\over4}I_1^2(M^2)+M^2J_1(M^2)\right]
+{n_s\over2}h_EI_1(m_E^2)I_1(M^2)
\nonumber\\*&&
+{n_s(n_s-1)\over4}g_3^2I_1^2(M^2)\biggr\}\;,
\label{f2mag}
\eqa
where the last two terms come from the diagrams with a quartic vertex
that connects two different species.

The integral $J_1$ has a pole in $\e$, which is cancelled by the
counterterm of the unit operator,
\beq
\delta f_E=-{d_AC_A\over4(4\pi)^2\epsilon}g_E^2\left(m_E^2+n_sM^2\right)\;.
\label{dfEct}
\eeq
The pole is proportional to the trace of the static self-energy at
zero momentum. In eq.~\eqref{eq:trace}, the trace runs over all $\cD$
components of the original gauge field. The $d$ spatial components
are massless. Using eqs.~\eqref{eq:nsdef} and~\eqref{eq:masses},
we find to leading order in $\lambda$
\begin{align}
 \Pi_{\mu\mu}(0)&=m_E^2+n_sM^2
 =2\cN\lambda\bmf(d-1+n_s)
 =4\cN^2\lambda\bmf ,
 \label{eq:trace}
\end{align}
where the explicit dependence on $d$ cancels in the last step, before
the sum-integrals are expanded in $\e$.

In the matching, the counterterm $\delta f_E$ is subtracted from the
hard contribution~\cite{BN}, and the coefficient of the unit operator
through order $\lambda^2$ is
\begin{equation}
 T f_E=\cF_0^{\rm hard}+\cF_1^{\rm hard}
       +\cF_2^{\rm hard}-T\delta f_E ,
 \label{eq:hardmatch}
\end{equation}
where $\lambda_0$ in
eq.~\eqref{eq:f1hard} is expressed in terms of $\lambda$ using
eq.~\eqref{eq:bare}.
The poles in $\e$ in $T f_E/\cF_{\rm ideal}$ at order
$x^2$ cancel,
\begin{equation}
 \frac{x^2}{\e}\left[
 \underbrace{\frac{3\cN(\cN+4)}{128}}_{\text{three loops}}
 +\underbrace{\frac{3\cN(4-\cN)}{128}}_{\text{coupling}}
 -\underbrace{\frac{3\cN}{16}}_{\text{unit operator}}\right]=0 .
 \label{eq:pole}
\end{equation}
Since the pole in $\delta f_E$ multiplies the trace in
eq.~\eqref{eq:trace}, we must keep the terms of order $\e$ in the
trace, and we obtain
\begin{equation}
 \frac{-T\delta f_E}{\cF_{\rm ideal}}
 =-\frac{3\cN}{16}x^2\left(\frac1\e+B\right)+O(\e x^2) .
 \label{eq:sub}
\end{equation}
The extra components contribute $2\e M_0^2$ to the trace, which is
$\e/\cN$ times its leading value, and their contribution
to eq.~\eqref{eq:sub} is therefore $-3x^2/16$ in both theories.
Adding eqs.~\eqref{eq:fideal}, \eqref{eq:symseries} and
\eqref{eq:sub}, we obtain the renormalized coefficient of the unit
operator,
\begin{align}
 \frac{T f_E}{\cF_{\rm ideal}}={}&1-\frac{3\cN}{8}x
 +\frac{3\cN}{64}x^2
 \bigg[(\cN+12)L+2\cN\gE+\cN+8\nonumber\\
 &+2(8-\cN)\,\zone+(\cN-4)\,\zthree
 +\frac{9\cN-76}{15}\ln2\bigg]+O(x^3).
 \label{eq:hardfinite}
\end{align}

In the soft contribution, the counterterm $\delta f_E$ cancels the
pole of each species
in eq.~\eqref{f2mag}, including that of each extra component.
Adding eqs.~\eqref{f2mag} and~\eqref{dfEct} and using
eq.~\eqref{gE}, we obtain in the limit
$\e\to0$
\begin{align}
 T(f_{M,2}+\delta f_E)={}&
 \frac{d_A\lambda T^2}{(4\pi)^2}
 \bigg[m_E^2\left(\frac34+\ln\frac{\Lambda}{2m_E}\right)
 +n_s M^2\left(\frac34+\ln\frac{\Lambda}{2M}\right)\nonumber\\
 &\hspace{18mm}+\frac{n_s}{2}m_E M+\frac{n_s(n_s-1)}4 M^2\bigg].
 \label{eq:soft2}
\end{align}
Since this expression is finite, we can set $n_s=2(\cN-1)$ and use the
leading-order mass parameters in eq.~\eqref{eq:leading}. The $2\e$
extra components therefore contribute to the finite part of
eq.~\eqref{eq:hardmatch}, but not to eq.~\eqref{eq:soft2}.
The dependence of eq.~\eqref{eq:soft2} on the factorization scale
$\Lambda$ is cancelled by the evolution of $f_E$,
\begin{equation}
 \Lambda\frac{\dd f_E}{\dd\Lambda}
 =-\frac{d_AC_Ag_E^2}{(4\pi)^2}(m_E^2+n_sM^2).
\end{equation}

\subsection{Three loops}
\begin{figure}[tp]
\centering
\includegraphics{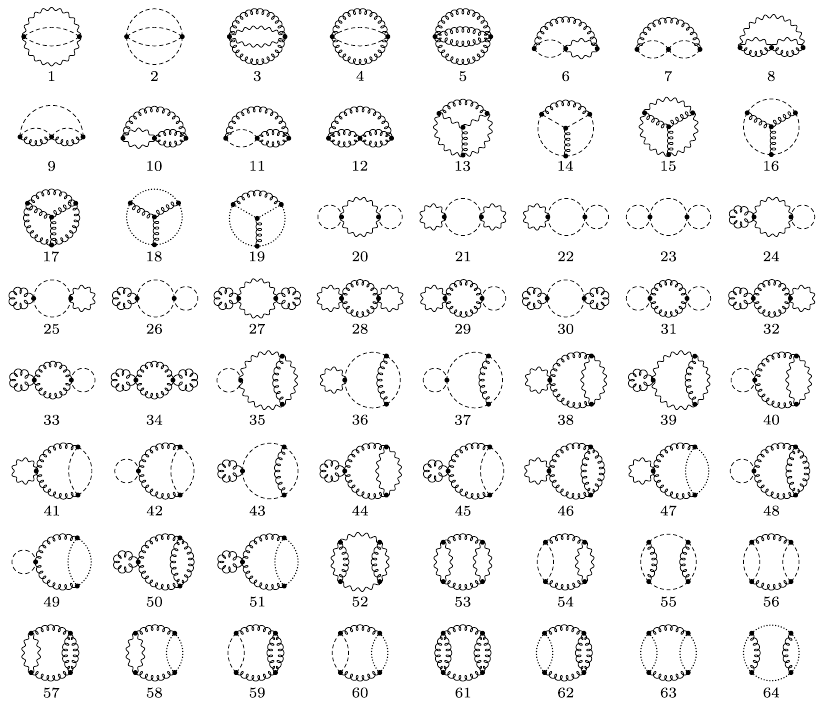}
\caption{Vacuum diagrams of ESYM at three loops, drawn as in
figure~\ref{fig:soft2}. For the couplings in eq.~\eqref{gE}, the
contribution of diagram $k$ to $f_{M,3}$ is $d_AC_A^2g_E^4F_k$,
as in eq.~\eqref{app3:fM3Fk}.}
\label{fig:soft3}
\end{figure}

The vacuum diagrams of ESYM at three loops are shown in
figure~\ref{fig:soft3}, and their individual contributions are given
in \app{app:vac3}. As a check of their ultraviolet divergences, we
first keep the three couplings independent. The mass counterterms of
ESYM are calculated in \app{app:ct}. For $n_s$ scalars, they are
\bqa
\delta M^2&=&{C_A^2\over8(4\pi)^2\epsilon}\left[(n_s-1)(3g_3^2-g_E^2)(g_3^2-g_E^2)
+(3h_E-g_E^2)(h_E-g_E^2)\right]\;,
\label{dM2ct}
\\
\delta m_E^2&=&{n_sC_A^2\over8(4\pi)^2\epsilon}(3h_E-g_E^2)(h_E-g_E^2)\;.
\label{dmE2ct}
\eqa
The counterterms vanish for the tree-level couplings~\eqref{gE},
\beq
\delta m_E^2=\delta M^2=0\;,
\label{dmzero}
\eeq
and the evolution equations for $m_E^2$ and $M^2$ are therefore $\Lambda\,\dd m_E^2/\dd\Lambda=\Lambda\,\dd M^2/\dd\Lambda=0$ to
this order. For independent couplings, the poles of the three-loop vacuum diagrams add up to
\bqa
f_{M,3}\big|_{\rm pole}&=&{n_sd_AC_A^2\over16(4\pi)^3\epsilon}\left\{(3h_E-g_E^2)(h_E-g_E^2)m_E\right.
\nonumber\\*&&\left.
+\left[(n_s-1)(3g_3^2-g_E^2)(g_3^2-g_E^2)
+(3h_E-g_E^2)(h_E-g_E^2)\right]M\right\}\;,
\label{fM3pole}
\eqa
which is cancelled by the one-loop diagrams with a mass counterterm,
$\tfrac12d_A[\delta m_E^2 I_1(m_E^2)+n_s\delta M^2 I_1(M^2)]$.
For the couplings in eq.~\eqref{gE}, the pole vanishes for any
$n_s$, and the $2\e$ extra components therefore give no finite
contribution at this order. Adding the contributions of the diagrams,
we obtain
\bqa
f_{M,3}&=&d_A\lambda^2T^2\biggl[R_1(m_E)+n_sR_1(M)+n_sR_2(M,m_E)
\nonumber\\*&&
+{n_s(n_s-1)\over2}R_2(M,M)+R_3\biggr]\;,
\label{fM3ns}
\eqa
where $R_3$ is the sum of the diagrams 20--23 in
figure~\ref{fig:soft3}, and $R_1(m)$ and $R_2(a,b)$ are the sums of
the remaining diagrams with massive lines of one species with mass $m$
and of two species with masses $a$ and $b$, respectively,
\bqa
R_1(m)&=&{m\over(4\pi)^3}\left({89\over24}+{1\over6}\pi^2-{11\over6}\ln2\right)\;,
\label{R1fn}
\\
R_2(a,b)&=&{1\over(4\pi)^3}\biggl\{{13\over12}(a+b)+b\ln{a\over a+b}+a\ln{b\over a+b}
\nonumber\\*&&
+{1\over12ab}\left[a^3\ln{a\over a+b}+b^3\ln{b\over a+b}\right]\biggr\}\;,
\label{R2fn}
\\
R_3&=&-{1\over8(4\pi)^3}\biggl\{{n_s^2M^2\over m_E}+{n_s\left[(n_s-1)M+m_E\right]^2\over M}\biggr\}\;.
\label{R3fn}
\eqa
Equation~\eqref{fM3ns} has no pole in $\e$ and does not depend on the
scale $\Lambda$.

For $\cN=1$, we set $n_s=0$, and only the term $R_1(m_E)$ remains,
which is the three-loop contribution in electrostatic
QCD~\cite{BN}.
For $\cN=2$, there are two pairs $(A_0,\Phi_I)$ and
one pair $(\Phi_1,\Phi_2)$, and we obtain
\bqa
f_{M,3}&=&d_A\lambda^2T^2\left[R_1(m_E)+2R_1(M)+2R_2(M,m_E)+R_2(M,M)\right]
\nonumber\\*&&
-{d_A\lambda^2T^2\over(4\pi)^3}\left[{M^2\over2m_E}+{(M+m_E)^2\over4M}\right]\;.
\label{fM3N2}
\eqa
The integrals $U_{i,0}(M^2,m_E^2)$ with two different masses, which
are defined in
eq.~\eqref{uij}, appear in diagrams 1 and 54 and enter
eq.~\eqref{fM3N2} only
through the term $2R_2(M,m_E)$. With the leading-order mass
parameters, $m_{E0}/M_0=\sqrt2$, and this term gives the
logarithm of $1+\sqrt2$ in the final result.
As a check, we note that for $m_E=M$ all $n_s+1$ fields are equivalent. The
coefficients of $R_1(M)$ and $R_2(M,M)$ are then $n_s+1$ and
$n_s(n_s+1)/2$, and $R_3=-n_s^2(n_s+1)M/[8(4\pi)^3]$.

\subsection{Terms of order \texorpdfstring{$\lambda^{5/2}$}{lambda to the power 5/2}}
There are two contributions to the free energy at order
$\lambda^{5/2}$. The first is the three-loop
contribution~\eqref{fM3ns} with the leading-order mass parameters,
and the second comes from the next-to-leading-order terms of the mass
parameters in the one-loop contribution~\eqref{eq:soft1}. Expanding
$m^3=(m_0^2+\Delta m^2)^{3/2}$, we obtain
\begin{align}
 \left.\cF\right|_{\lambda^{5/2}}={}&
 T f_{M,3}(m_{E0},M_0)
 -\frac{d_AT}{8\pi}\left(m_{E0}\Delta m_E^2+
 2(\cN-1)M_0\Delta M^2\right).
 \label{eq:f5}
\end{align}
Using eqs.~\eqref{eq:emass} and~\eqref{eq:smass},
the second term in eq.~\eqref{eq:f5} divided by
$\cF_{\rm ideal}\,x^{5/2}$ is
\begin{align}
 \frac{3}{32}\sqrt{\frac{\cN}{2}}\bigg\{
 2(4-\cN)(L+\gE)-\frac{8\cN}{3}\ln2
 +\frac{\cN-1}{\sqrt2}\left[4(L+\gE)+8\ln2\right]\bigg\}.
 \label{eq:ring5}
\end{align}
This term contains all the explicit dependence on $\Lambda$ at this
order. The corrections to the mass parameters in the two-loop
contribution~\eqref{eq:soft2} first contribute
at order $\lambda^3$.

\section{Free energy through order \texorpdfstring{$\lambda^{5/2}$}{lambda to the power 5/2}}\label{sec:results}
\subsection{Results}
We use the leading-order masses~\eqref{eq:leading} in
eqs.~\eqref{eq:soft1} and~\eqref{eq:soft2}. Equation~\eqref{eq:f5}
includes the correction to eq.~\eqref{eq:soft1} from the two-loop
mass parameters. Adding eqs.~\eqref{eq:hardfinite}, \eqref{eq:soft1},
\eqref{eq:soft2} and~\eqref{eq:f5}, we obtain in the $\DRb$ scheme
\begin{align}
 \frac{\cF}{\cF_{\rm ideal}}&=1+a_2 x+a_3x^{3/2}
 +\left(a_4+\frac{3\cN}8\ln x\right)x^2
 +a_5 x^{5/2}+O(x^3\ln x), \label{eq:free}\\
 a_2&=-\frac{3\cN}8,\qquad
 a_3=\sqrt{\frac{\cN}{2}}\left(1+\frac{\cN-1}{\sqrt2}\right),
 \label{eq:low}
\end{align}
where $x=\lambda(\Lambda)/\pi^2$ and
$\cF_{\rm ideal}=-d_A\cN\pi^2T^4/24$. The two terms in the
parentheses in $a_3$ are the contributions from $A_0$ and from the
physical scalars. The logarithm of $x$ comes from
eq.~\eqref{eq:soft2}, where both $\ln[\Lambda/(2m_E)]$ and
$\ln[\Lambda/(2M)]$ contain $-\tfrac12\ln x$, and its coefficient is
therefore proportional to the trace in eq.~\eqref{eq:trace}.

For $\cN=1$, the coefficients $a_4$ and $a_5$ are
\begin{align}
 a_4&=-\frac9{64}(L+1)+\frac3{32}\gE+\frac{21}{32}\,\zone
       -\frac9{64}\,\zthree-\frac{427}{320}\ln2,\label{eq:one4}\\
 a_5&=\sqrt2\left[\frac9{32}(L+\gE)+\frac7{32}\ln2
       -\frac{89}{128}-\frac{\pi^2}{32}\right],\label{eq:one5}
\end{align}
and for $\cN=2$, they are
\begin{align}
 a_4={}&-\frac38-\frac{3\sqrt2}{8}+\frac38\gE-\frac3{16}L
     +\frac98\,\zone-\frac3{16}\,\zthree-\frac{179}{80}\ln2,
      \label{eq:two4}\\
 a_5={}&-\frac{123}{128}-\frac{33\sqrt2}{32}
       -\frac{1+\sqrt2}{32}\pi^2
       +\frac38\left(1+\frac1{\sqrt2}\right)(L+\gE)\nonumber\\
 &+\left(-\frac5{32}+\frac{13\sqrt2}{16}\right)\ln2
      +\left(\frac{25}{64}+\frac{7\sqrt2}{32}\right)\ln(1+\sqrt2).
       \label{eq:two5}
\end{align}
These results are valid for any $N_c$. Through order $\lambda^{3/2}$,
they agree with ref.~\cite{VM} and, for $\cN=2$ and $N_c=2$, with
ref.~\cite{Paik:2009iz}. For $\cN=2$, the terms of
order $\lambda^2$ were calculated in ref.~\cite{TD}.\footnote{For $\cN=2$,
the rational constant of $a_4$ is $-3/8$ if the effective theory
contains the $2+2\e$ scalar components of eq.~\eqref{eq:nsdef}, as here,
and $-3/16$ if it contains two. The difference is the product of the
pole in eq.~\eqref{dfEct} and the $2\e$ in $n_s$. The coefficient $a_5$
is the same in both cases.}
There is no term of order $\lambda^{5/2}\ln\lambda$, since the mass
counterterms of ESYM vanish, eq.~\eqref{dmzero}.

The dependence of $a_4$ and $a_5$ on the scale $\Lambda$ satisfies
\begin{equation}
 \frac{\partial a_4}{\partial L}=\frac{4-\cN}{8}a_2,\qquad
 \frac{\partial a_5}{\partial L}=\frac{3(4-\cN)}{16}a_3.
 \label{eq:rg}
\end{equation}
This dependence cancels the running of the coupling in the terms
$a_2x$ and $a_3x^{3/2}$, respectively. The logarithm of $x$ in
eq.~\eqref{eq:free} first
contributes to the dependence on $\Lambda$ at order $x^3\ln x$.

\subsection{Check against QCD}
$\cN=1$ SYM theory is a gauge theory with one Majorana fermion in the
adjoint representation. We set $T_F=C_A/2$, $C_F=C_A$ and $d_F=d_A/2$
in the QCD result~\cite{AZ1,AZ2,ZK,BN} in the modified minimal
subtraction scheme ($\MSb$) and obtain
\begin{align}
 \frac{\cF}{\cF_{\rm ideal}}\bigg|_{\MSb}={}&1-\frac38
 \frac{\lambda}{\pi^2}+\frac1{\sqrt2}\lp{3/2}
 +\bigg[\frac38\ln\frac{\lambda}{\pi^2}-\frac9{64}L-\frac{19}{128}
 +\frac3{32}\gE\nonumber\\
 &+\frac{21}{32}\,\zone-\frac9{64}\,\zthree-\frac{427}{320}\ln2\bigg]
 \lp{2}\nonumber\\
 &+\sqrt2\left[\frac9{32}(L+\gE)+\frac7{32}\ln2-\frac{87}{128}
 -\frac{\pi^2}{32}\right]\lp{5/2}
 +O(\lambda^3\ln\lambda),
 \label{eq:FN1MS}
\end{align}
where $\lambda$ is now the $\MSb$ coupling. The one-loop relation
between the two couplings is~\cite{AKT,MV}
\begin{equation}
 x_{\DRb}=x_{\MSb}\left(1+\frac{x_{\MSb}}{48}\right)+O(x_{\MSb}^3),
 \label{eq:scheme}
\end{equation}
so that reexpanding the $\DRb$ result in $x_{\MSb}=\lambda_{\MSb}/\pi^2$
shifts $a_4$ by $-1/128$ and $a_5$ by $\sqrt2/64$, in agreement
with eq.~\eqref{eq:FN1MS}. At order $\lambda^2$, this
is a check of both the reduction in eq.~\eqref{eq:symresult}
and the trace in eq.~\eqref{eq:trace}. If we omitted the $2\e$ extra
components in the counterterm $\delta f_E$ and in the soft
contribution, the rational constant in eq.~\eqref{eq:one4} would be
$-9/64+3/16=3/64$. In ordinary dimensional
regularization, the gauge field has $d+1$ components in the hard
diagrams as well, and there are no extra components.

\subsection{Convergence of the weak-coupling expansion}
In table~\ref{tab:split}, we give the numerical values of $a_4$ and
of the two contributions to
$a_5$ in eq.~\eqref{eq:f5} at the scales $\Lambda=2\pi T$ and
$\Lambda=4\pi T$. At $\Lambda=2\pi T$, the three-loop
diagrams of ESYM give most of $a_5$ in both theories. The contribution
from the mass parameters changes sign between the two scales, while
the three-loop diagrams do not depend on $\Lambda$.
\begin{table}[tbp]
\centering
\begin{tabular}{ccrrrr}
\toprule
$\cN$ & $\Lambda$ & $a_4$ & Mass parameters & Three loops & $a_5$\\
\midrule
1 & $2\pi T$ & $ 0.297973$ & $-0.168644$ & $-1.082536$ & $-1.251179$\\
2 & $2\pi T$ & $ 0.002342$ & $-0.053192$ & $-1.879870$ & $-1.933062$\\
\addlinespace
1 & $4\pi T$ & $ 0.200499$ & $ 0.107054$ & $-1.082536$ & $-0.975482$\\
2 & $4\pi T$ & $-0.127624$ & $ 0.390537$ & $-1.879870$ & $-1.489333$\\
\bottomrule
\end{tabular}
\caption{The coefficients $a_4$ and $a_5$ in eq.~\eqref{eq:free} and
the two contributions to $a_5$ in eq.~\eqref{eq:f5}, which add up to
$a_5$ before rounding.}
\label{tab:split}
\end{table}

\begin{table}[tbp]
\centering
\begin{tabular}{ccrrrrr}
\toprule
$\cN$ & $\lambda$ & $\lambda$ term & $\lambda^{3/2}$ term & $\lambda^2$ term &
$\lambda^{5/2}$ term & $\cF/\cF_{\rm ideal}$\\
\midrule
1 & 0.5 & $-0.018998$ & $0.008063$ & $-0.002106$ & $-0.000723$ & $0.986237$\\
1 & 1.0 & $-0.037995$ & $0.022805$ & $-0.005755$ & $-0.004089$ & $0.974966$\\
1 & 2.0 & $-0.075991$ & $0.064503$ & $-0.012346$ & $-0.023128$ & $0.953038$\\
1 & 4.0 & $-0.151982$ & $0.182442$ & $-0.006688$ & $-0.130834$ & $0.892939$\\
\addlinespace
2 & 0.5 & $-0.037995$ & $0.019466$ & $-0.005735$ & $-0.001117$ & $0.974618$\\
2 & 1.0 & $-0.075991$ & $0.055057$ & $-0.017604$ & $-0.006317$ & $0.955146$\\
2 & 2.0 & $-0.151982$ & $0.155724$ & $-0.049067$ & $-0.035733$ & $0.918942$\\
2 & 4.0 & $-0.303964$ & $0.440455$ & $-0.110878$ & $-0.202137$ & $0.823476$\\
\bottomrule
\end{tabular}
\caption{The terms of order $\lambda$, $\lambda^{3/2}$, $\lambda^2$
and $\lambda^{5/2}$ in eq.~\eqref{eq:free} and
$\cF/\cF_{\rm ideal}$ through order $\lambda^{5/2}$ at
$\Lambda=2\pi T$, where $\lambda=\lambda(2\pi T)$. The term of
order $\lambda^2$ includes the logarithm.}
\label{tab:terms}
\end{table}

In table~\ref{tab:terms}, we show the successive terms in
eq.~\eqref{eq:free} at $\Lambda=2\pi T$ for four values of
$\lambda(2\pi T)$. At $\lambda=1$, the terms
decrease in magnitude with the order in both theories. At $\lambda=2$,
the term of order $\lambda^{5/2}$ is larger in magnitude than the
term of order $\lambda^2$ for $\cN=1$, and the term of
order $\lambda^{3/2}$ is larger in magnitude than the term of
order $\lambda$ for $\cN=2$.

\begin{figure}[tb]
\centering
\includegraphics[width=0.98\textwidth]{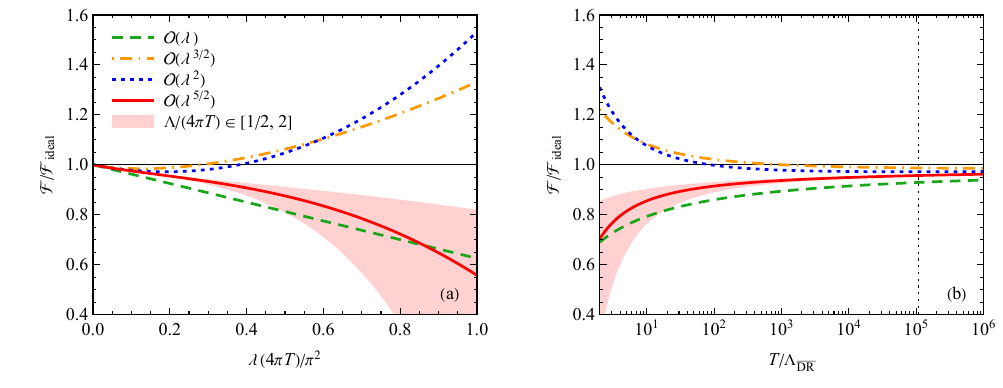}
\caption{$\cF/\cF_{\rm ideal}$ for $\cN=1$ as a function of
$\lambda(4\pi T)/\pi^2$ (a) and of $T/\Lambda_{\DRb}$ (b). The
band shows the variation at order $\lambda^{5/2}$ for
$\Lambda/(4\pi T)\in[1/2,2]$. To the right of the vertical line
in (b), at $T/\Lambda_{\DRb}\simeq10^5$, the terms decrease
in magnitude at $\Lambda=4\pi T$.}
\label{fig:n1}
\end{figure}

\begin{figure}[tb]
\centering
\includegraphics[width=.62\textwidth]{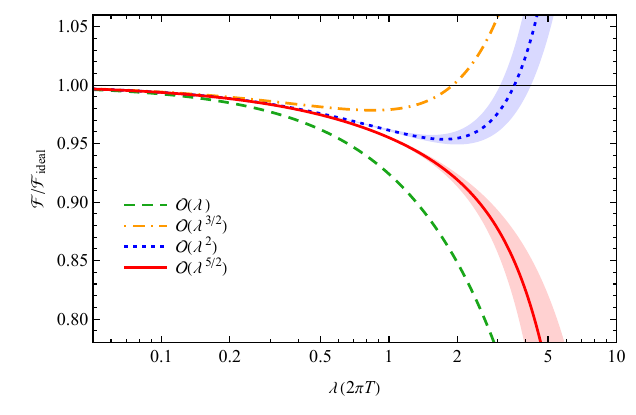}
\caption{$\cF/\cF_{\rm ideal}$ for $\cN=2$ as a function of
$\lambda(2\pi T)$ at $\Lambda=2\pi T$.
The bands show the variation between $\Lambda=\pi T$ and $4\pi T$
at orders $\lambda^2$ and $\lambda^{5/2}$.}
\label{fig:n2}
\end{figure}

In figures~\ref{fig:n1} and~\ref{fig:n2}, we show the successive
truncations of eq.~\eqref{eq:free} at the central scales
$\Lambda=4\pi T$ and $\Lambda=2\pi T$, respectively. For the dependence
on the scale $\Lambda$, we use the one-loop running coupling,
\begin{equation}
 \frac1{x(\Lambda)}=\frac1{x(\Lambda_0)}
      +\frac{4-\cN}{8}\ln\frac{\Lambda}{\Lambda_0}
      =\frac{4-\cN}{8}\ln\frac{\Lambda}{\Lambda_{\DRb}},
 \label{eq:running}
\end{equation}
where $\Lambda_0$ is a reference scale and $\Lambda_{\DRb}$ is the
one-loop scale parameter of each
theory. In each figure, the logarithms and the coupling are evaluated
at the same scale. Where the terms no longer decrease in magnitude,
the curves only serve to compare the truncations.

\begin{figure}[p]
\centering
\includegraphics[width=0.88\textwidth]{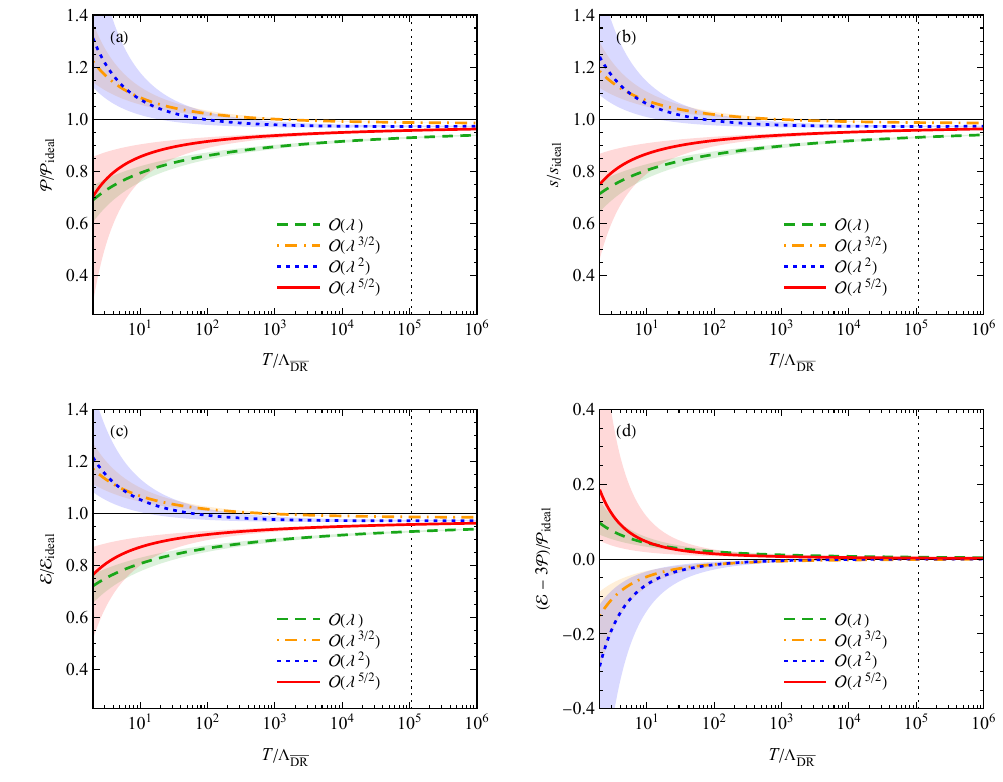}
\caption{The pressure (a), entropy density (b) and energy density (c)
of $\cN=1$ SYM theory normalized to their ideal-gas values, and
$(\mathcal E-3\mathcal P)/\mathcal P_{\rm ideal}$ (d), as functions of
$T/\Lambda_{\DRb}$. The curves are the successive truncations of
eq.~\eqref{eq:free} at $\Lambda=4\pi T$, and the bands show the
variation for $\Lambda/(4\pi T)\in[1/2,2]$. The vertical line is the
same as in figure~\ref{fig:n1}(b).}
\label{fig:thermo}
\end{figure}

\begin{figure}[p]
\centering
\includegraphics[width=0.46\textwidth]{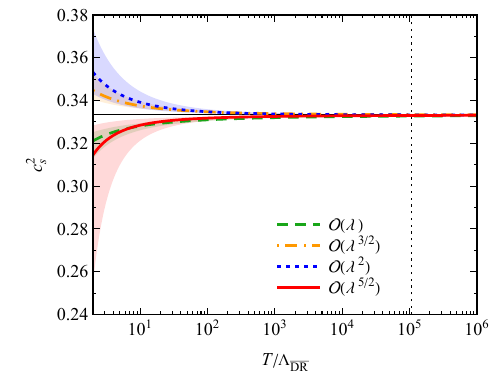}
\caption{The speed of sound squared of $\cN=1$ SYM theory as a function
of $T/\Lambda_{\DRb}$. The curves and the bands are as in
figure~\ref{fig:thermo}.}
\label{fig:cs2}
\end{figure}

\subsection{Thermodynamic functions}
At zero chemical potential the pressure is $\mathcal P=-\cF$,
the entropy density is $s=\dd\mathcal P/\dd T$, the energy density is
$\mathcal E=Ts-\mathcal P$ and the speed of sound squared is
$c_s^2=(\dd\mathcal P/\dd T)/(\dd\mathcal E/\dd T)$.
The subscript $\mathrm{ideal}$ denotes the ideal-gas value.
If $p=\mathcal P/\mathcal P_{\rm ideal}$ and a dot denotes
$\dd/\dd\ln T$ at fixed $\Lambda/T$, these relations give
\begin{align}
 \frac{s}{s_{\rm ideal}}&=p+\frac14\dot p,&
 \frac{\mathcal E}{\mathcal E_{\rm ideal}}&=p+\frac13\dot p,&
 \frac{\mathcal E-3\mathcal P}{\mathcal P_{\rm ideal}}&=\dot p,&
 c_s^2&=\frac{4p+\dot p}{12p+7\dot p+\ddot p}.
 \label{eq:thermo}
\end{align}
For example, $\dot p=3\cN(4-\cN)x^2/64+O(x^{5/2})$.
In figures~\ref{fig:thermo} and~\ref{fig:cs2}, we show these functions
for $\cN=1$. They are obtained from the successive truncations of the
pressure with the one-loop running coupling, and the ratios in
eq.~\eqref{eq:thermo} are evaluated without expanding them in powers
of $x$. The vertical line refers to the terms in the pressure, and
the relative size of the terms changes after differentiation.

\section{Conclusions}\label{sec:conclusions}
The cancellation found by Arnold and Zhai in the three-loop free
energy follows from an integration by parts in the spatial momentum
at fixed Matsubara frequency. For the static mode the surface term
at zero momentum vanishes only after the zero-momentum self-energy
has been subtracted. The radial equation relates the $00$ component
of the subtracted one-loop self-energy to its trace for both bosonic
and fermionic loops. For a common propagator of power $\alpha$,
the coefficient of the longitudinal integral in eq.~\eqref{eq:main} is
$(d-1-\alpha)/[2(d-1)]$. At $\alpha=2$ this coefficient is of
order $\e$, and the integral is finite. This gives the hard
contribution in eq.~\eqref{eq:symresult}.

We have calculated the free energy of $\cN=1$ and $\cN=2$ SYM
theories through order $\lambda^{5/2}$. For $\cN=2$, we have also
determined the mass parameter of the two physical scalars at two
loops. In RDR the $2\e$ extra
components of the gauge field contribute to the trace in
eq.~\eqref{eq:trace}. Their contribution to $Tf_E/\cF_{\rm ideal}$
is $-(3/16)(\lambda/\pi^2)^2$, since the trace multiplies a pole in the counterterm
of the unit operator. For $\cN=1$, our result agrees with the QCD
result for one adjoint Majorana fermion after conversion of the
coupling.

The term of order $\lambda^{5/2}$ comes from the three-loop vacuum
diagrams of ESYM and the two-loop mass corrections in the one-loop
diagrams. We have calculated the three-loop diagrams
for $n_s$ adjoint scalars. For $n_s=0$ we recover the result of
Braaten and Nieto~\cite{BN}. For $\cN=2$, the two-mass integrals
$U_{i,0}$ enter only through $2R_2(M_0,m_{E0})$. The mass ratio
$m_{E0}/M_0=\sqrt2$ gives the $\ln(1+\sqrt2)$ in
eq.~\eqref{eq:two5}. With the tree-level couplings the mass
counterterms of ESYM vanish for any $n_s$. Neither theory has
a term of order $\lambda^{5/2}\ln\lambda$.

\acknowledgments
The application to supersymmetric Yang--Mills theory builds on joint
work with Jens O.~Andersen, Margaret E.~Carrington, Gabor Kunstatter
and Michael Strickland~\cite{DST,ADST,CKT}.
Q.D.\ is supported by the National Natural Science Foundation of China
under Grant No.~12305135, by the Guangxi Natural Science Foundation
under Grant No.~2023GXNSFBA026027 and by the Guangxi Young Elite
Scientist Sponsorship Program under Grant No.~GXYESS2026074.
U.T.\ acknowledges support from the Department of Mathematics and
Natural Sciences at Prince Mohammad Bin Fahd University.

We used OpenAI's Codex and Anthropic's Claude Code with publicly
available models for cross-checks of the calculations and for
improving the text.

\appendix
\section{Tadpoles and static integrals}\label{app:one}
The tadpoles $b_j$ and $f_j$ are the bosonic and fermionic
sum-integrals of $(Q^2)^{-j}$. At zero chemical potential
the spatial integral at fixed frequency gives
\begin{equation}
 b_j=\frac{2T}{(4\pi)^{d/2}}\msf^\e(2\pi T)^{d-2j}
 \frac{\Gamma(j-d/2)}{\Gamma(j)}\zeta(2j-d),\qquad
 f_j=(2^{2j-d}-1)b_j .
\end{equation}
This expression also defines $b_\alpha$ for noninteger $\alpha$.
With $L=\ln[\Lambda/(4\pi T)]$, the terms needed for the finite parts are
\begin{align}
 b_1&=\frac{T^2}{12}\left[1+2\e\left(1+L+\zone\right)\right]+O(\e^2),&
 f_1&=\left(-\half+\e\ln2\right)b_1+O(\e^2),\nonumber\\
 (4\pi)^2 b_2&=\frac1\e+2L+2\gE+O(\e),&
 f_2&=b_2+\frac{4\ln2}{(4\pi)^2}+O(\e).
\end{align}
For $\alpha=2$ the static integral $A^a(\alpha)$ of
eq.~\eqref{eq:staticmaster} is proportional to
$\si_K\dw\,\Pi^a(K)/K^2$. At fixed $Q_0$ we set $m=|Q_0|$ and
combine the two massive denominators with a Feynman parameter $x$.
Integrating over $\mathbf q$ gives a power of $m^2+x(1-x)k^2$.
For a static line of power $j$, the $\mathbf k$ integral and
the beta integral then give
\begin{align}
 P_j(m)&=\int_{k,q}\frac{1}{(k^2)^j(q^2+m^2)[(q+k)^2+m^2]}\nonumber\\
 &=\msf^{2\e}\frac{(m^2)^{d-2-j}}{(4\pi)^d}
 \frac{\Gamma(d/2-j)\Gamma(2+j-d)\Gamma(1+j-d/2)^2}
      {\Gamma(d/2)\Gamma(2+2j-d)}.\label{pj}
\end{align}
We sum $T^2 P_1(|Q_0|)$ and $-T^2Q_0^2 P_2(|Q_0|)$ over $Q_0$. The
zero mode has no scale and vanishes. The sums over positive integers give
$\zeta(4\e)$ and $(2^{4\e}-1)\zeta(4\e)$, respectively for $b$ and $f$.
Thus
\begin{align}
 \frac{(4\pi)^2}{T^2}\si_K\frac{\dw}{K^2}\left(\Pi^b(K),\Pi^f(K)\right)
 &=\left(-\frac1{4\e}-\frac12-L-\ln(2\pi),-\ln2\right)+O(\e),\\
 A^a(2)&=\frac{\e}{2(1+\e)}\si_K\frac{\dw\,\Pi^a(K)}{K^2}.
\end{align}

The ratio in the last equation is exact. For general $\alpha$ we
replace $P_2$ by $P_\alpha$ in the frequency
sum for $A^a(\alpha)$. In particular the factor multiplying the bosonic
result to obtain the fermionic one is $2^{4\epsilon-4+2\alpha}-1$.
This gives the static term in eq.~\eqref{eq:main} without taking
a limit of a massive integral.

\section{The static self-energy of the gauge field for general \texorpdfstring{$\cD$}{D}}\label{app:selfenergy}
In this appendix we give the three quantities in the two-loop
matching of $m_E^2$, eq.~\eqref{eq:mEmatch}, for an $SU(N_c)$ gauge
theory with Dirac fermions in a representation with group factors
$T_F$ and $C_F$. We work in general covariant gauge with gauge
parameter $\xi$, for arbitrary dimension $\cD$ of the metric and of
the Dirac algebra, and for arbitrary dimension $d$ of the spatial
momenta. As in \csec{sec:mEtwoloop}, the trace of the unit matrix in
spinor space is ${\rm Tr}\,1=4$ for any $\cD$. For adjoint
Majorana fermions $T_F$ and $C_F$ are replaced as in
eq.~\eqref{eq:adjsub}.

\begin{figure}[t]
\centering
\includegraphics{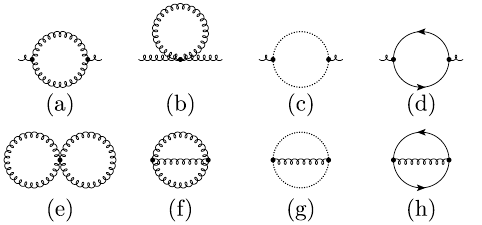}
\caption{One-loop diagrams for the static gauge-field self-energy
(a)--(d) and two-loop vacuum diagrams (e)--(h). The two-loop
one-particle-irreducible self-energy diagrams are obtained from
(e)--(h) by attaching two external gauge-field lines in all possible
ways. The spiral, solid and dotted lines denote gauge fields, Dirac
fermions and ghosts, respectively.}
\label{fig:electricgraphs}
\end{figure}

For positive integers $a$ and $j$, we first integrate over the
spatial momentum at fixed frequency $P_0$. Summing over $P_0$ gives
\begin{equation}
 \si_P\frac{P_0^{2a}}{(P^2)^{j+a}}
 =b_j\prod_{i=0}^{a-1}\frac{2j+2i-d}{2(j+i)},
 \label{eq:sumintreduce}
\end{equation}
and the same relation holds for fermionic frequencies with $b_j$
replaced by $f_j$. For $a=2$ and $j=2$ it gives
$\si_PP_0^4/(P^2)^4=\tfrac1{24}(4-d)(6-d)b_2$. This reduces the
sum-integrals with $P_0^2$ and $P_0^4$ in ref.~\cite{BN} to $b_j$
and $f_j$.

We generated the self-energy diagrams with FeynArts and
evaluated them with FeynCalc~\cite{FA,FC,FC10}. The external Lorentz
indices are contracted with the static direction, and the external
momentum is $K=(0,\mathbf k)$. After the Wick rotation each diagram
is a sum of terms with powers of $P_0$, $Q_0$ and $P\cdot Q$ in the
numerator and integer powers of $P^2$, $Q^2$ and $(P+Q)^2$ in the
denominator. Writing $P\cdot Q=[(P+Q)^2-P^2-Q^2]/2$ and relabeling
the loop momenta, each term in which one of the three denominators
is absent or appears in the numerator factorizes into products of
the one-loop sum-integrals of eq.~\eqref{eq:sumintreduce}, after the
angular average
\begin{equation}
 \left\langle(\mathbf p\cdot\mathbf q)^{2r}\right\rangle
 =\frac{\Gamma(r+\frac12)\Gamma(\frac d2)}
 {\Gamma(\frac12)\Gamma(r+\frac d2)}\,p^{2r}q^{2r}
\end{equation}
over independent spatial directions, where $r$ is a nonnegative
integer.

For terms with all three propagators we take $P+Q+R=0$ and label
the squared propagator, if present, by $P$. If the weight is
symmetric under $Q\leftrightarrow R$ and the two frequencies have
the same statistics, we can average the numerator over this
interchange, as in appendix~C of ref.~\cite{CKT}. For example,
\begin{equation}
 P_0Q_0\ \longrightarrow\ \frac12 P_0(Q_0+R_0)
 =-\frac12 P_0^2,\qquad
 2Q_0R_0=P_0^2-Q_0^2-R_0^2 .
 \label{eq:relabel}
\end{equation}
For bosonic frequencies this leaves the three structures
\begin{equation}
 \si_{P,Q}\frac{P_0^2}{(P^2)^2Q^2(P+Q)^2},\qquad
 \si_{P,Q}\frac{Q_0^2}{(P^2)^2Q^2(P+Q)^2},\qquad
 \si_{P,Q}\frac{1}{P^2Q^2(P+Q)^2},
\end{equation}
whose coefficients vanish in the sum over diagrams for every $\cD$
and $\xi$. In the fermion diagrams we interchange only lines
with the same statistics. The corresponding terms also cancel.
Here and in eqs.~\eqref{eq:Pi1gen}--\eqref{eq:bgslope}, $g$ denotes
the bare coupling with the scale factor removed, $g^2=\lambda_0/C_A$.
The prime on the self-energy denotes differentiation with respect
to $k^2$ at $k^2=0$. We obtain
\begin{align}
 \Pi_{00}^{(1)}(0)&=g^2(d-1)\left[(\cD-2)C_A\,b_1-4T_Ff_1\right],
 \label{eq:Pi1gen}\\
 \Pi_{00}^{(1)\prime}(0)&=g^2\left\{-\frac{C_A}6
 \left[(d-4)(\cD+1)-3\xi(d-2)+18\right]b_2
 +\frac23(d-1)T_Ff_2\right\},
 \label{eq:Pi1pgen}\\
 \Pi_{00}^{(2)}(0)&=g^4\bigg\{\frac{C_A}2
 \Big[(d-2)\big(\xi(d-1)-(d-9)\big)-2\cD(d-3)\Big]
 \left[(\cD-2)C_A\,b_1-4T_Ff_1\right]b_2\nonumber\\
 &\hspace{12mm}+4C_FT_F(\cD-2)(d-3)(b_1-f_1)f_2\bigg\},
 \label{eq:Pi2gen}
\end{align}
where $T_F$ includes the sum over flavors. Only
$\Pi_{00}^{(1)\prime}$ and $\Pi_{00}^{(2)}$ depend on the gauge
parameter, and the combination in eq.~\eqref{eq:mEmatch} is
independent of it. The $\xi$ dependence of
$-\Pi_{00}^{(1)}\Pi_{00}^{(1)\prime}$, which is
$-\tfrac12g^4\xi(d-2)(d-1)C_A[(\cD-2)C_Ab_1-4T_Ff_1]b_2$, cancels against
that of $\Pi_{00}^{(2)}$. For $\cD=d+1$ and $\xi=1$,
eqs.~\eqref{eq:Pi1gen}--\eqref{eq:Pi2gen} reproduce
eqs.~(19), (20) and (22) of ref.~\cite{BN} exactly in $\e$, once the sum-integrals
of that reference with powers of $P_0$ in the numerator are expressed
in terms of $b_j$ and $f_j$ using eq.~\eqref{eq:sumintreduce}. We
use eq.~\eqref{eq:bare} for the two supersymmetric theories.

Inserting eqs.~\eqref{eq:Pi1gen}--\eqref{eq:Pi2gen} into
eq.~\eqref{eq:mEmatch} gives
\begin{align}
 m_E^2={}&\Pi_{00}^{(1)}(0)\left\{1+g^2C_A\left[4
 -\frac{(\cD-2)(4-d)}6-\frac{(\cD-2)(d-3)}{d-1}\right]b_2
 -\frac23(d-1)g^2T_Ff_2\right\}\nonumber\\
 &+4g^4C_FT_F(\cD-2)(d-3)(b_1-f_1)f_2 .
 \label{eq:mEcomb}
\end{align}
We checked eq.~\eqref{eq:mEcomb} in background-field Feynman gauge.
Let $V_2(v)$ be the two-loop contribution to the effective
potential for a constant background $A_0=vH$, where $H$ is a
Cartan generator with $\mathrm{Tr}\,H^2=1/2$ in the fundamental
representation. The pure gauge calculation is given in
refs.~\cite{BGKP,DGK}. We expand in $v$ before integration, as
in strict perturbation theory. The static integrals in
this expansion have no scale and vanish. For a nonzero frequency $\omega$ the
spatial tadpole is proportional to $|\omega|^{d-2}$. Differentiating
twice with respect to a shift of $\omega$ and summing gives
$-2(d-3)b_2$ for a boson and $-2(d-3)f_2$ for a fermion.

The gluon and ghost graphs, (e)--(g) in
figure~\ref{fig:electricgraphs}, together carry the factor
$(\cD-2)^2$. In the fermion graph (h) the contraction of the Dirac matrices gives
a single factor $\cD-2$. The curvature of the potential and the
one-loop slope of the self-energy in the background gauge are
\begin{gather}
 V_2''(0)=-g^2 C_A\frac{(\cD-2)(d-3)}{d-1}\,b_2\,
                 \Pi_{00}^{(1)}(0)
 +4g^4 C_F T_F(\cD-2)(d-3)(b_1-f_1)f_2,
 \label{eq:curvature}\\
 \Pi_{00}^{(1)\prime}(0)\Big|_{\rm bg}=g^2\left\{
 C_A\left[\frac{(\cD-2)(4-d)}6-4\right]b_2
 +\frac23(d-1)T_F f_2\right\}.
 \label{eq:bgslope}
\end{gather}
The primes in eq.~\eqref{eq:curvature} denote derivatives with respect
to $v$. In eq.~\eqref{eq:bgslope} the subscript denotes the background
gauge. In this gauge the one-loop self-energy at zero momentum is
again eq.~\eqref{eq:Pi1gen}. Inserting
eqs.~\eqref{eq:curvature} and \eqref{eq:bgslope} in the pole
condition~\eqref{eq:mEmatch} reproduces eq.~\eqref{eq:mEcomb}.
A separate one-loop calculation in general covariant gauge gives
eqs.~\eqref{eq:Pi1gen} and \eqref{eq:Pi1pgen}. Since $m_E^2$ is
gauge independent, these checks together determine
eq.~\eqref{eq:Pi2gen} for arbitrary $\xi$.

\subsection{Scheme conversion without physical scalars}
For a gauge theory with Dirac fermions and no physical scalars we
can instead set $\cD=4$ and renormalize with
$\beta_0=(11C_A-4T_F)/3$. In this case the result is
\begin{align}
 m_E^2={}&\frac{g^2T^2}{3}\bigg\{C_A+T_F
 +\e\bigg[C_A\Big(1+2\,\zone+2L\Big)
 +T_F\Big(1-2\ln2+2\,\zone+2L\Big)\bigg]\nonumber\\*
 &+\frac{g^2}{(4\pi)^2}\bigg[
 C_A^2\Big(\frac43+\frac{22}3(\gE+L)\Big)
 +C_AT_F\Big(\frac83-\frac{16}3\ln2+\frac{14}3(\gE+L)\Big)\nonumber\\*
 &+T_F^2\Big(\frac43-\frac{16}3\ln2-\frac83(\gE+L)\Big)
 -6C_FT_F\bigg]\bigg\},
 \label{eq:mERDRgen}
\end{align}
where $g$ is the $\DRb$ coupling and $T_F$ includes the sum over
flavors. At order $g^4$ the difference from the $\MSb$ result is
$-\tfrac19C_A(C_A+T_F)\,g^4T^2/(4\pi)^2$. This is the effect of the
one-loop conversion
$g^2_{\MSb}=g^2_{\DRb}[1-C_Ag^2/(3(4\pi)^2)]$ on the leading term.
The four-dimensional Lorentz and Dirac algebra gives no
additional finite term.
The scheme dependence comes from the factors $\cD-2$ and $\cD+1$ and
from the term $-2\cD(d-3)$ in the first square bracket of
eq.~\eqref{eq:Pi2gen}. In the RDR scheme, $\cD=4$, this bracket becomes
$8+(d-2)(d-1)(\xi-1)$, which is $8$ for $\xi=1$, while for $\cD=d+1$
and $\xi=1$ it is $-2(d-1)(d-5)=8-8\e^2$. For any $\xi$ the two
differ only at order $\e^2$, which does not affect the finite part of
$\Pi_{00}^{(2)}(0)$. The differences of order $\e$ from the factors
$\cD-2$ cancel among $\Pi_{00}^{(1)}(0)\Pi_{00}^{(1)\prime}(0)$,
$\Pi_{00}^{(2)}(0)$ and the coupling counterterm. The finite shift
$-\tfrac19C_A(C_A+T_F)g^4T^2/(4\pi)^2$ in eq.~\eqref{eq:mERDRgen} comes
from the factor $\cD+1$ in eq.~\eqref{eq:Pi1pgen}, which for $\cD=4$
increases the finite part of $\Pi_{00}^{(1)\prime}(0)$ by
$C_Ag^2/[3(4\pi)^2]$.

\section{Two-loop mass counterterms in ESYM}
\label{app:ct}

\begin{figure}[p]
\centering
\includegraphics{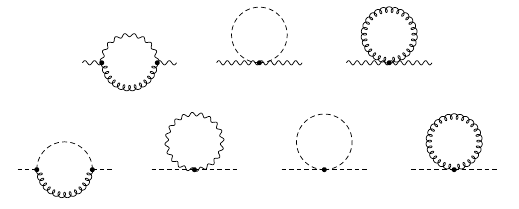}
\caption{One-loop self-energy diagrams of $A_0$ (top) and $\Phi_I$
(bottom) in ESYM, drawn as in figure~\ref{fig:soft2}.}
\label{fig:SEeft1}
\end{figure}
\begin{figure}[p]
\centering
\includegraphics{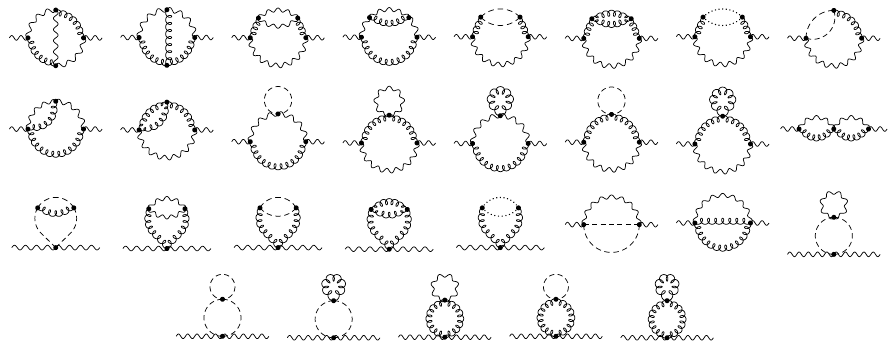}
\caption{Two-loop self-energy diagrams of $A_0$ in ESYM, drawn as in
figure~\ref{fig:soft2}. Mirror-image diagrams are not shown separately.}
\label{fig:SEeft2A0}
\end{figure}
\begin{figure}[p]
\centering
\includegraphics{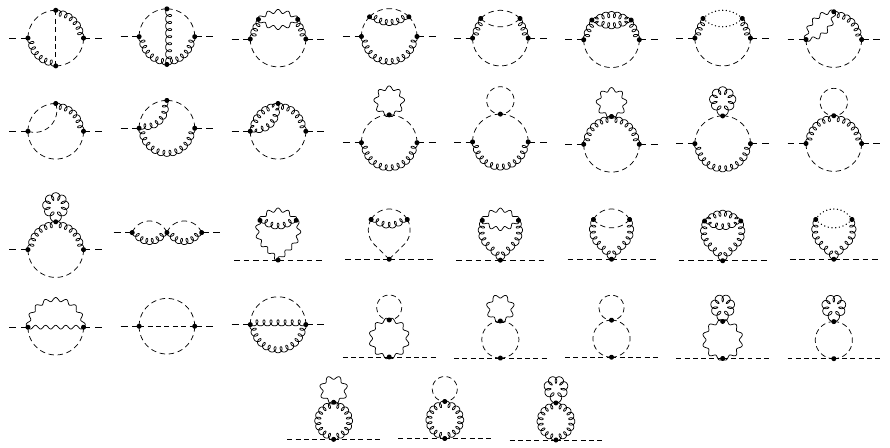}
\caption{Two-loop self-energy diagrams of $\Phi_I$ in ESYM, drawn as in
figure~\ref{fig:soft2}. Mirror-image diagrams are not shown separately.}
\label{fig:SEeft2Phi}
\end{figure}
In this appendix, we calculate the mass counterterms $\delta M^2$ and $\delta m_E^2$ in eqs.~\eqref{dM2ct}
and~\eqref{dmE2ct}. The one-loop diagrams in figure~\ref{fig:SEeft1} have no logarithmic divergence.
At two loops, we consider the gauge field $A_i^a$ and $n_s+1$ adjoint scalars $\varphi_\alpha^a$,
$\alpha=0,1,\ldots,n_s$, with $(D_i\varphi_\alpha)^a=\partial_i\varphi_\alpha^a+g_Ef^{abc}A_i^b\varphi_\alpha^c$, where
$f^{abc}$ are the structure constants, and
independent quartic couplings $g_{\alpha\beta}^2=g_{\beta\alpha}^2$,
\beq
{\cal L}_{\rm int}=\sum_{\alpha<\beta}{g_{\alpha\beta}^2\over2}\left(f^{abc}\varphi_\alpha^b\varphi_\beta^c\right)^2\;.
\label{Lint}
\eeq
With ${\rm Tr}(t^at^b)={1\over2}\delta^{ab}$, the quartic interactions in eq.~\eqref{lagesym} are of this form with
$\varphi_0=A_0$, $\varphi_I=\Phi_I$, $g_{0I}^2=h_E$ and $g_{IJ}^2=g_3^2$ for $I\neq J$, where $I,J=1,\ldots,n_s$. The
counterterm $\delta m_\alpha^2$ for $\varphi_\alpha$ cancels the ultraviolet pole of the two-loop self-energy of
$\varphi_\alpha$ at zero external momentum. We evaluate the two-loop self-energy diagrams, which have the topologies
of figures~\ref{fig:SEeft2A0} and~\ref{fig:SEeft2Phi}, in general covariant gauge with $\delta_{ii}=d$. At zero
external momentum, the only ultraviolet divergence comes from the two-loop sunset integral. Its ultraviolet pole
$1/[4(4\pi)^2\epsilon]$ is independent of the masses. We obtain
\beq
\delta m_\alpha^2={C_A^2\over8(4\pi)^2\epsilon}\sum_{\beta\neq\alpha}\left(3g_{\alpha\beta}^2-g_E^2\right)
\left(g_{\alpha\beta}^2-g_E^2\right)\;.
\label{dmalpha}
\eeq
Each scalar $\varphi_\beta$ with $\beta\neq\alpha$ contributes separately to $\delta m_\alpha^2$. The diagrams with
two quartic vertices give the term $3g_{\alpha\beta}^4$, the diagrams with one quartic vertex and a gluon line give
$-4g_E^2g_{\alpha\beta}^2$, and the diagrams in which $\varphi_\beta$ appears only in a loop on a gluon line give
$g_E^4$. The diagrams that involve only $\varphi_\alpha$, the gauge field and the ghost add up to zero, and the
dependence on $\xi$ cancels in the sum of the diagrams. For $\alpha=0$, the $n_s$ terms in eq.~\eqref{dmalpha} have
$g_{0I}^2=h_E$, which gives $\delta m_E^2$ in eq.~\eqref{dmE2ct}. For $\alpha=I\geq1$, one term has $g_{I0}^2=h_E$ and
$n_s-1$ terms have $g_{IJ}^2=g_3^2$, which gives $\delta M^2$ in eq.~\eqref{dM2ct}. With the tree-level
couplings~\eqref{gE}, we have $g_{\alpha\beta}^2=g_E^2$ for all $\alpha\neq\beta$. Every term in eq.~\eqref{dmalpha}
then vanishes, and we obtain eq.~\eqref{dmzero} for any $n_s$.

\section{Integrals in the effective theory}
\label{app:3dints}

In the three-dimensional effective theory, loop diagrams contain integrals over three-momenta. Infrared and
ultraviolet divergences are both regulated dimensionally. We use the notation
\beq
\int_p=\left({e^{\gE}\mub^2\over4\pi}\right)^\epsilon\int{d^{d}p\over(2\pi)^{d}}\;,
\label{int3d}
\eeq
where $d=3-2\epsilon$, $\Lambda$ is the renormalization scale, $\int_{pq}=\int_p\int_q$ and
$\int_{pqr}=\int_p\int_q\int_r$. The one-loop integrals are defined by
\beq
I_n(m^2)=\int_p{1\over(p^2+m^2)^n}\;,
\label{in}
\eeq
which are given by
\beq
I_n(m^2)={\Gamma(n-{3\over2}+\epsilon)\over(4\pi)^{3/2}\Gamma(n)}\left({e^{\gE}\mub^2\over m^2}\right)^\epsilon
m^{3-2n}\;.
\label{inexact}
\eeq
The one-loop integrals needed here are
\bqa
I_0'(m^2)&=&{m^3\over4\pi}\left({\mub\over2m}\right)^{2\epsilon}\left[{2\over3}+{16\over9}\epsilon
+O(\epsilon^2)\right]\;,
\label{I0p}
\\
I_1(m^2)&=&{m\over4\pi}\left({\mub\over2m}\right)^{2\epsilon}\left[-1-2\epsilon+O(\epsilon^2)\right]\;,
\label{I1}
\\
I_2(m^2)&=&{1\over4\pi m}\left({\mub\over2m}\right)^{2\epsilon}\left[{1\over2}+O(\epsilon^2)\right]\;,
\label{I2}
\eqa
where the prime denotes differentiation of eq.~\eqref{in} with respect to $n$.

Several two-loop integrals factorize into products of the one-loop integrals of eq.~\eqref{in}. Those that do not factorize
have the form~\cite{BN}
\bqa
J_n(m^2)&=&\int_{pq}{1\over(p^2+m^2)(q^2+m^2)^n(p-q)^2}\;,
\label{jn}
\\
K_n(m^2)&=&\int_{pq}{1\over(p^2+m^2)(q^2+m^2)[(p-q)^2]^n}\;.
\label{kn}
\eqa
We need the integrals $J_1$, $J_2$ and $K_2$, which are given by
\bqa
J_1(m^2)&=&{1\over(4\pi)^2}\left({\mub\over m}\right)^{4\epsilon}
\left[{e^{\gE\epsilon}\Gamma({1\over2}+\epsilon)\over\Gamma({1\over2})}\right]^2{1\over4\epsilon(1-2\epsilon)}
\nonumber\\*
&=&{1\over(4\pi)^2}\left({\mub\over2m}\right)^{4\epsilon}\left[{1\over4\epsilon}+{1\over2}+O(\epsilon)\right]\;,
\label{J1}
\\
J_2(m^2)&=&{\epsilon\over m^2}J_1(m^2)
\nonumber\\*
&=&{1\over(4\pi)^2m^2}\left({\mub\over2m}\right)^{4\epsilon}\left[{1\over4}+O(\epsilon)\right]\;,
\label{J2}
\\
K_2(m^2)&=&-{\epsilon\over2(1+\epsilon)m^2}J_1(m^2)
\nonumber\\*
&=&{1\over(4\pi)^2m^2}\left({\mub\over2m}\right)^{4\epsilon}\left[-{1\over8}+O(\epsilon)\right]\;.
\label{K2}
\eqa

Some three-loop integrals factorize, either into products of one-loop integrals or into the product of a
two-loop and a one-loop integral. The other single-mass three-loop integrals have the form~\cite{BN}
\bqa\nonumber
M_{i,j}(m^2)&=&\int_{pqr}{1\over(p^2+m^2)(q^2+m^2)(r^2+m^2)^i}
\\* &&\times
{1\over[(p-q)^2]^j(q-r)^2(r-p)^2}\;,
\label{mij}
\\ \nonumber
N_{i,j}(m^2)&=&\int_{pqr}{1\over(p^2+m^2)(q^2+m^2)[(q-r)^2+m^2]}
\\* &&\times
{1\over[(r-p)^2+m^2](r^2)^i[(p-q)^2]^j}\;,
\label{nij}
\\ \nonumber
L_{i,j}(m^2)&=&\int_{pqr}{1\over(p^2+m^2)[(r-p)^2+m^2]^i(q^2+m^2)^j}
\\* &&\times
{1\over[(q-r)^2+m^2]r^2(p-q)^2}\;.
\label{lij}
\eqa
The specific integrals that are needed are, with the argument $m^2$ suppressed~\cite{BN},
\bqa
M_{0,0}&=&{m\over(4\pi)^3}\left({\mub\over2m}\right)^{6\epsilon}
\times\left[-{1\over2\epsilon}-4+O(\epsilon)\right]\;,
\label{M00}
\\
M_{-1,1}&=&{m\over(4\pi)^3}\left({\mub\over2m}\right)^{6\epsilon}
\times\left[{1\over4\epsilon}+2+O(\epsilon)\right]\;,
\label{Mm11}
\\
M_{-2,2}&=&{m\over(4\pi)^3}\left({\mub\over2m}\right)^{6\epsilon}
\times\left[-{1\over4\epsilon}-{3\over2}+O(\epsilon)\right]\;,
\label{Mm22}
\\
M_{1,0}&=&{1\over(4\pi)^3m}\left({\mub\over2m}\right)^{6\epsilon}
\times\left[{\pi^2\over12}+O(\epsilon)\right]\;,
\label{M10}
\\
M_{0,1}&=&{1\over(4\pi)^3m}\left({\mub\over2m}\right)^{6\epsilon}
\times\left[-{1\over8\epsilon}+{1\over4}+O(\epsilon)\right]\;,
\label{M01}
\\
M_{2,0}&=&{1\over(4\pi)^3m^3}\left({\mub\over2m}\right)^{6\epsilon}
\times\left[-{1\over4}+{\pi^2\over24}+O(\epsilon)\right]\;,
\label{M20}
\\
N_{0,0}&=&{m\over(4\pi)^3}\left({\mub\over2m}\right)^{6\epsilon}
\times\left[-{1\over\epsilon}-8+4\ln2+O(\epsilon)\right]\;,
\label{N00}
\\
N_{1,-1}&=&{m\over(4\pi)^3}\left({\mub\over2m}\right)^{6\epsilon}
\times\left[2-4\ln2+O(\epsilon)\right]\;,
\label{N1m1}
\\
N_{1,0}&=&{1\over(4\pi)^3m}\left({\mub\over2m}\right)^{6\epsilon}
\times\left[\ln2+O(\epsilon)\right]\;,
\label{N10}
\\
N_{2,0}&=&{1\over(4\pi)^3m^3}\left({\mub\over2m}\right)^{6\epsilon}
\times\left[-{1\over24}-{1\over12}\ln2+O(\epsilon)\right]\;,
\label{N20}
\\
N_{1,1}&=&{1\over(4\pi)^3m^3}\left({\mub\over2m}\right)^{6\epsilon}
\times\left[{1\over4}-{1\over4}\ln2+O(\epsilon)\right]\;.
\label{N11}
\eqa
We also need $M_{1,-1}$ and $L_{1,-1}$. Their sum is easier to compute than each of them
separately~\cite{BN},
\beq
M_{1,-1}+L_{1,-1}=-M_{0,0}+2I_1J_1\;.
\label{ML}
\eeq
We write $(p-q)^2=(p^2+m^2)+(q^2+m^2)-2m^2-2p\cdot q$ in the numerator of $M_{1,-1}$. The first two terms give
integrals that vanish in dimensional regularization, and we obtain
\beq
M_{1,-1}(m^2)=-2m^2M_{1,0}(m^2)-2Z(m^2)\;,
\label{M1m1red}
\eeq
where
\bqa\nonumber
Z(m^2)&=&\int_{pqr}{1\over(p^2+m^2)(q^2+m^2)(r^2+m^2)}
\\* &&\times
{p\cdot q\over(q-r)^2(r-p)^2}\;.
\label{Zdef}
\eqa
The integral $Z$ is given in ref.~\cite{ZK},
\beq
Z(m^2)=-{m\over(4\pi)^3}\left[{\pi^2\over12}+{1\over4}+O(\epsilon)\right]\;.
\label{J3j}
\eeq
Using eqs.~\eqref{I1}, \eqref{J1}, \eqref{M00}, \eqref{M10} and~\eqref{ML}--\eqref{J3j}, we obtain
\bqa
M_{1,-1}&=&{m\over(4\pi)^3}\left({\mub\over2m}\right)^{6\epsilon}\left[{1\over2}+O(\epsilon)\right]\;,
\label{M1m1}
\\
L_{1,-1}&=&{m\over(4\pi)^3}\left({\mub\over2m}\right)^{6\epsilon}\left[{3\over2}+O(\epsilon)\right]\;.
\label{L1m1}
\eqa

The three-loop diagrams with two species of massive lines also involve the integrals
\bqa\nonumber
U_{i,0}(m_1^2,m_2^2)&=&\int_{pqr}{1\over(p^2+m_1^2)[(r-p)^2+m_1^2](q^2+m_2^2)}
\\* &&\times
{1\over[(q-r)^2+m_2^2](r^2)^i}\;,
\label{uij}
\eqa
which are unchanged when $m_1$ and $m_2$ are exchanged and reduce to $N_{i,0}(m^2)$ for $m_1=m_2=m$. These
integrals are given in appendix~F of ref.~\cite{CKT}, where $T^3U_{1,0}$, $T^3U_{2,0}$ and $T^3U_{0,0}$ are
denoted by $J_{\rm 3m}$, $J_{\rm 3p}$ and $J_{\rm 3n}$, respectively,
\bqa\nonumber
U_{1,0}(m_1^2,m_2^2)&=&{1\over2(4\pi)^3m_1}\ln{m_1+m_2\over m_2}
+{1\over2(4\pi)^3m_2}\ln{m_1+m_2\over m_1}
\\* &&
+O(\epsilon)\;,
\label{U10}
\\ \nonumber
U_{2,0}(m_1^2,m_2^2)&=&-{m_1+m_2\over48(4\pi)^3m_1^2m_2^2}
\\* \nonumber&&
-{1\over24(4\pi)^3m_2^3}\ln{m_1+m_2\over m_1}
-{1\over24(4\pi)^3m_1^3}\ln{m_1+m_2\over m_2}
\\* &&
+O(\epsilon)\;,
\label{U20}
\\ \nonumber
U_{0,0}(m_1^2,m_2^2)&=&{1\over2}\left[N_{0,0}(m_1^2)+N_{0,0}(m_2^2)\right]
\\* \nonumber&&
+{2m_1\over(4\pi)^3}\ln{m_1+m_2\over2m_1}
+{2m_2\over(4\pi)^3}\ln{m_1+m_2\over2m_2}
\\* &&
+O(\epsilon)\;.
\label{U00}
\eqa
Equation~\eqref{U00} is a special case of the basketball integral with four different
masses calculated in refs.~\cite{Rajantie:1996np,Kajantie:2003ax}.
For $m_1=m_2=m$, eqs.~\eqref{U10}--\eqref{U00} reduce to eqs.~\eqref{N10}, \eqref{N20} and~\eqref{N00}. The
integrals with two
different masses enter the three-loop free energy only through the function $R_2(a,b)$ in eq.~\eqref{R2fn}.

\section{Individual three-loop diagrams}
\label{app:vac3}

In this appendix, we list the contributions from the three-loop diagrams in figure~\ref{fig:soft3}. We write the
three-loop contribution to the free energy as
\beq
f_{M,3}=d_AC_A^2g_E^4\sum_{k=1}^{64}F_k\;,
\label{app3:fM3Fk}
\eeq
where $F_k$ is the contribution of diagram $k$ in figure~\ref{fig:soft3} after factoring out $d_AC_A^2g_E^4$
and summing over scalar species, with $g_3^2=h_E=g_E^2$. We work in Feynman gauge. Diagrams 1--5 are basketball diagrams,
diagrams 6--12 have a four-point vertex that is joined to each of two three-point vertices by two lines, and diagrams
13--19 have the topology of a tetrahedron. Diagrams 20--34 consist of a bubble with a tadpole at each of its two
vertices, diagrams 35--51 have a tadpole at a four-point vertex, and diagrams 52--64 consist of two bubbles joined by
two lines. Within each topology, diagrams with fewer gluon and ghost lines come first, and for the same number,
diagrams with more $A_0$ lines, then more $\Phi_I$ lines, then more gluon lines. Diagrams with the same number of
lines of each species are ordered by the species of the two lines of the bubble in diagrams 20--34, of the tadpole
in diagrams 35--51, and of the two lines that join the bubbles in diagrams 52--64, in the order $A_0$, $\Phi_I$,
gluon, ghost.

Thirty-four of the diagrams vanish. The diagrams with $k=5$, 12, 17--19, 24--34, 39, 43--51 and 61--64
are zero in dimensional regularization, because each of them is, or contains as a factor, a vacuum integral with only
massless gluon and ghost propagators, which has no scale. The diagrams with $k=6$, 7, 10 and 11 vanish after the
sum over color indices. In each of them, the factor $f^{abc}$ from the vertex that joins a bubble of $A_0$ or
$\Phi_I$ lines to a gluon line is antisymmetric in the color indices $a$ and $c$ of the bubble, while the four-point
vertex at the other end of the bubble is symmetric in them.

The remaining thirty diagrams are expressed in terms of the one-loop integrals $I_n(m^2)$, eq.~\eqref{in}, the
two-loop integrals $J_n(m^2)$ and $K_n(m^2)$, eqs.~\eqref{jn} and~\eqref{kn}, the three-loop integrals $M_{i,j}(m^2)$,
$N_{i,j}(m^2)$ and $L_{i,j}(m^2)$, eqs.~\eqref{mij}--\eqref{lij}, and the three-loop integrals with two different
masses $U_{i,0}(m_1^2,m_2^2)$, eq.~\eqref{uij}. Their expansions in $\epsilon$ are given in
appendix~\ref{app:3dints}.

The diagrams whose massive lines all belong to one species are the same functions of the mass for $A_0$ and for the
scalars $\Phi_I$. They are given in terms of the functions
\bqa
W_8(m)&=&-4M_{0,0}+2I_1J_1+8m^2M_{1,0}
+M_{1,-1}\;,
\label{app3:W8}
\\
W_{13}(m)&=&4N_{0,0}+2N_{1,-1}+4L_{1,-1}+4M_{0,0}-20I_1J_1
\nonumber\\*&&
+20m^2N_{1,0}-32m^2M_{1,0}+16m^4N_{1,1}\;,
\label{app3:W13}
\\
W_{15}(m)&=&2I_1J_1+4M_{-1,1}+8m^2M_{1,0}+M_{1,-1}\;,
\label{app3:W15}
\\
W_{52}(m)&=&I_1^2I_2-4I_1J_1+8m^2I_1J_2-16m^2M_{1,0}
+16m^4M_{2,0}+4M_{0,0}\;,
\label{app3:W52}
\\
W_{57}(m)&=&(11-2\delta_{ii})M_{0,0}+32m^2M_{0,1}
-4(2\delta_{ii}-3)\left(M_{-1,1}+M_{-2,2}\right)\;,
\label{app3:W57}
\\
W_{58}(m)&=&M_{0,0}+4M_{-1,1}+4M_{-2,2}\;,
\label{app3:W58}
\eqa
where all the integrals have the argument $m^2$, and $\delta_{ii}=d$ is the trace over the spatial indices of the
gauge field. The diagrams with two species of massive lines, with masses $a$ and $b$, are given in terms of the
functions
\bqa
W_{35}(a,b)&=&\left[-I_1(a^2)I_2(a^2)+2J_1(a^2)
-4a^2J_2(a^2)\right]I_1(b^2)\;,
\label{app3:W35}
\\
W_{38}(a,b)&=&\left[4a^2K_2(a^2)+J_1(a^2)\right]I_1(b^2)\;,
\label{app3:W38}
\\
W_{53}(a,b)&=&{1\over d-1}\biggl[U_{0,0}+4(a^2+b^2)U_{1,0}+16a^2b^2U_{2,0}
-2I_1(a^2)J_1(b^2)
\nonumber\\*&&
-2I_1(b^2)J_1(a^2)-8b^2I_1(a^2)K_2(b^2)-8a^2I_1(b^2)K_2(a^2)\biggr]\;,
\label{app3:W53}
\eqa
where the integrals $U_{i,0}$ have the arguments $(a^2,b^2)$. In $W_{35}(a,b)$ and $W_{38}(a,b)$, $a$
is the mass of the lines of the two-loop diagram and $b$ is the mass of the tadpole. Evaluating the diagrams, we obtain
\bqa
F_1&=&-{3n_s\over8}U_{0,0}(M^2,m_E^2)\;,
\label{app3:F1}
\\
F_2&=&-{3n_s(n_s-1)\over16}N_{0,0}(M^2)\;,
\\
F_3&=&-{3\over8}\delta_{ii}M_{0,0}(m_E^2)\;,
\\
F_4&=&-{3n_s\over8}\delta_{ii}M_{0,0}(M^2)\;,
\\
F_8&=&-{3\over8}W_8(m_E)\;,
\\
F_9&=&-{3n_s\over8}W_8(M)\;,
\\
F_{13}+F_{15}&=&-{1\over16}\left[W_{13}(m_E)-2W_{15}(m_E)\right]\;,
\\
F_{14}+F_{16}&=&-{n_s\over16}\left[W_{13}(M)-2W_{15}(M)\right]\;,
\\
F_{20}&=&-{n_s^2\over4}I_1^2(M^2)I_2(m_E^2)\;,
\\
F_{21}&=&-{n_s\over4}I_1^2(m_E^2)I_2(M^2)\;,
\\
F_{22}&=&-{n_s(n_s-1)\over2}I_1(m_E^2)
\times I_1(M^2)I_2(M^2)\;,
\\
F_{23}&=&-{n_s(n_s-1)^2\over4}I_1^2(M^2)I_2(M^2)\;,
\\
F_{35}&=&{n_s\over2}W_{35}(m_E,M)\;,
\\
F_{36}&=&{n_s\over2}W_{35}(M,m_E)\;,
\\
F_{37}&=&{n_s(n_s-1)\over2}W_{35}(M,M)\;,
\\
F_{38}&=&-{1\over4}W_{38}(m_E,m_E)\;,
\\
F_{40}&=&-{n_s\over4}W_{38}(m_E,M)\;,
\\
F_{41}&=&-{n_s\over4}W_{38}(M,m_E)\;,
\\
F_{42}&=&-{n_s^2\over4}W_{38}(M,M)\;,
\\
F_{52}&=&-{1\over4}W_{52}(m_E)\;,
\\
F_{53}&=&-{1\over16}W_{53}(m_E,m_E)\;,
\\
F_{54}&=&-{n_s\over8}W_{53}(M,m_E)\;,
\\
F_{55}&=&-{n_s\over4}W_{52}(M)\;,
\\
F_{56}&=&-{n_s^2\over16}W_{53}(M,M)\;,
\\
F_{57}&=&{1\over16}W_{57}(m_E)\;,
\\
F_{58}&=&{1\over16}W_{58}(m_E)\;,
\\
F_{59}&=&{n_s\over16}W_{57}(M)\;,
\\
F_{60}&=&{n_s\over16}W_{58}(M)\;.
\label{app3:F60}
\eqa
\begin{table}[tbp]
\centering
\renewcommand{\arraystretch}{1.2}
\begin{tabular}{clclcl}
\toprule
$k$ & $p_k$ & $k$ & $p_k$ & $k$ & $p_k$\\
\midrule
1 & $3n_s(M{+}m_E)/16$ & 22 & $0$ & 52 & $m_E/4$\\
2 & $3n_s(n_s{-}1)M/16$ & 23 & $0$ & 53 & $0$\\
3 & $9m_E/16$ & 35 & $-n_sM/4$ & 54 & $0$\\
4 & $9n_sM/16$ & 36 & $-n_sm_E/4$ & 55 & $n_sM/4$\\
8 & $-9m_E/16$ & 37 & $-n_s(n_s{-}1)M/4$ & 56 & $0$\\
9 & $-9n_sM/16$ & 38 & $m_E/16$ & 57 & $-13m_E/32$\\
13+15 & $m_E/8$ & 40 & $n_sM/16$ & 58 & $-m_E/32$\\
14+16 & $n_sM/8$ & 41 & $n_sm_E/16$ & 59 & $-13n_sM/32$\\
20 & $0$ & 42 & $n_s^2M/16$ & 60 & $-n_sM/32$\\
21 & $0$ & & & & \\
\bottomrule
\end{tabular}
\caption{The poles of the nonvanishing three-loop contributions $F_k$ in eqs.~\eqref{app3:F1}--\eqref{app3:F60},
$F_k=p_k/[(4\pi)^3\epsilon]+O(\epsilon^0)$, with $g_3^2=h_E=g_E^2$.}
\label{tab:poles3}
\end{table}

The factors of $n_s$ count the assignments of the scalars $\Phi_I$ to the dashed lines in figure~\ref{fig:soft3}. The
four-point vertices from the terms proportional to $h_E$ and $g_3^2$ in eq.~\eqref{lagesym} join two lines of one
species to two lines of a different species.
For independent couplings $g_E$, $g_3$ and $h_E$, the factor $g_E^4$ in eq.~\eqref{app3:fM3Fk} is replaced by a
factor $c_k$ in each term, where $c_k=g_E^4$ except for
\bqa
&&c_1=c_{20}=c_{21}=h_E^2\;,\hspace{0.3cm}c_2=c_{23}=g_3^4\;,\hspace{0.3cm}c_{22}=h_Eg_3^2\;,
\nonumber\\*
&&c_{35}=c_{36}=g_E^2h_E\;,\hspace{0.3cm}c_{37}=g_E^2g_3^2\;.
\label{app3:ck}
\eqa

The poles in $\epsilon$ of the individual contributions are listed in table~\ref{tab:poles3}. The contributions
$F_{20}$--$F_{23}$, $F_{53}$, $F_{54}$ and $F_{56}$ have no poles. With
$g_3^2=h_E=g_E^2$, the poles cancel in the sum. For independent couplings, the sum of the poles of
$d_AC_A^2\sum_kc_kF_k$ is eq.~\eqref{fM3pole}.

Adding the contributions, we obtain
\bqa
\sum_{k=1}^{64}F_k&=&R_1(m_E)+n_sR_1(M)+n_sR_2(M,m_E)
\nonumber\\*&&
+{n_s(n_s-1)\over2}R_2(M,M)+R_3\;,
\label{app3:sum}
\eqa
where $R_1(m)$ is the sum of the diagrams with one species of mass $m$,
\bqa
R_1(m)&=&-{3\over8}\delta_{ii}M_{0,0}(m^2)-{3\over8}W_8(m)
\nonumber\\*&&
-{1\over16}W_{13}(m)+{1\over8}W_{15}(m)-{1\over4}W_{38}(m,m)
\nonumber\\*&&
-{1\over4}W_{52}(m)-{1\over16}W_{53}(m,m)+{1\over16}W_{57}(m)
+{1\over16}W_{58}(m)\;,
\label{app3:R1def}
\eqa
$R_2(a,b)$ is the sum of the diagrams with two species of masses $a$ and $b$,
\bqa
R_2(a,b)&=&-{3\over8}U_{0,0}(a^2,b^2)
+{1\over2}\left[W_{35}(a,b)+W_{35}(b,a)\right]
\nonumber\\*&&
-{1\over4}\left[W_{38}(a,b)+W_{38}(b,a)\right]
-{1\over8}W_{53}(a,b)\;,
\label{app3:R2def}
\eqa
and $R_3=F_{20}+F_{21}+F_{22}+F_{23}$ is the sum of the diagrams 20--23. The sum
of the diagrams with $A_0$, gluon and ghost lines only is
$R_1(m_E)=F_3+F_8+F_{13}+F_{15}+F_{38}+F_{52}+F_{53}+F_{57}+F_{58}$.
Inserting the integrals of appendix~\ref{app:3dints}, we obtain, up to terms of order $\epsilon$, the functions
$R_1(m)$, $R_2(a,b)$ and $R_3$ in eqs.~\eqref{R1fn}--\eqref{R3fn}. In each of the three sums, the poles in
$\epsilon$ cancel, and the sums do not depend on the renormalization scale $\Lambda$. Inserting eq.~\eqref{app3:sum}
into eq.~\eqref{app3:fM3Fk} and using $d_AC_A^2g_E^4=d_A\lambda^2T^2$, we obtain eq.~\eqref{fM3ns}.

\end{document}